\documentclass{jfm}
\usepackage{upmath}
\usepackage{etoolbox}
\makeatletter
\let\ps@titlepage\ps@headings
\renewcommand{\pagelimitfooter}{}
\patchcmd{\@maketitle}{\vspace*{10\p@}\addvspace{5pc}}{\vspace*{4\p@}}{}{\errmessage{Title spacing patch failed}}
\patchcmd{\@maketitle}{(Received xx; revised xx; accepted xx)\hfill}{}{}{\errmessage{Article history patch failed}}
\makeatother

\usepackage{caption}
\usepackage{xcolor}
\usepackage{graphicx}
\usepackage{amsmath}
\usepackage{newtxmath}
\usepackage{natbib}
\usepackage{hyperref}
\hypersetup{
    colorlinks = true,
    pdftitle = {Direct numerical simulation of supersonic flat-plate turbulent boundary layers with adverse pressure gradients},
    pdfauthor = {Ruixin Li, Fuzhou Lyu, Lihao Zhao and Chunxiao Xu},
    linkcolor = {blue!45!black},
    urlcolor   = {blue!60!black},
    citecolor  = black,
}

\title{Direct numerical simulation of supersonic flat-plate turbulent boundary layers with adverse pressure gradients}

\author{
    Ruixin Li\aff{1}\thanks{These authors contributed equally to this work.},
    Fuzhou Lyu\aff{1}\footnotemark[1],
    Lihao Zhao\aff{1}
    \and
    Chunxiao Xu\aff{1}\corresp{\email{xucx@tsinghua.edu.cn}}
}

\affiliation{
    \aff{1}Key Laboratory of Applied Mechanics,
    Ministry of Education, Institute of Fluid Mechanics,
    Department of Engineering Mechanics,
    Tsinghua University, Beijing 100084, PR China
}

\begin{document}

\maketitle

\begin{abstract}
Direct numerical simulations of adiabatic flat-plate turbulent boundary layers with adverse pressure gradients are performed at inlet Mach numbers $\mathit{Ma}_{\mathrm{in}}=1.58$ and $5.86$. For the higher Mach number, a characteristic-based reverse-design method is proposed for the external compression field and coupled with compressible equivalent boundary-layer inflow and characteristic relaxation at the upper boundary. At comparable kinematic pressure-gradient strengths, the lower-Mach-number layer thickens downstream, whereas the higher-Mach-number layer contracts by $32.3\%$, with the sonic line moving towards the wall as the Reynolds numbers increase. Mean streamlines descend more steeply than the contracting edge, so that fluid continues to enter the layer. Under nearly isentropic compression, the density rise accompanying modest external deceleration more than offsets the thickening associated with this influx. Despite the contraction, the kinematic shape factor remains nearly constant and the outer velocity defect retains streamwise self-similarity. A local hybrid stress scale incorporating the pressure gradient collapses the peak Reynolds shear stresses across Mach numbers. Owing to the near balance between outward heat transport and inward shear work, the corresponding shear-work scale likewise collapses the outer turbulent heat-flux profiles. At the wall, the skin-friction coefficient rises by $13.1\%$ as the wall-to-edge density ratio increases, while a compressible Renard--Deck decomposition shows that turbulent production, increasingly shifted towards the outer layer, becomes the primary dynamical contributor to skin friction under strong adverse pressure gradients. Strong adverse-pressure-gradient compression preserves the nearly quadratic mean velocity--temperature relation while depressing the adiabatic recovery factor below its zero-pressure-gradient value.
\end{abstract}

\section{Introduction}\label{sec:intro}

Adverse pressure gradients (APGs) arise wherever an aerodynamic flow decelerates to recover pressure, including flows over lifting surfaces, through diffusers and within supersonic or hypersonic intake systems. Deceleration amplifies the mean velocity defect, redistributes turbulent stresses towards the outer layer and alters momentum and heat exchange with the wall \citep{lewis1972,spalart1993,marusic1995}. In compressible boundary layers, these dynamical adjustments are inseparable from thermodynamic compression. Streamwise pressure recovery reduces the edge Mach number while raising the static temperature and density, modifying the coupling between velocity gradients, wall shear stress and boundary-layer thickness. The coupling between pressure-gradient and compressibility effects has motivated comparisons with low-speed boundary layers using compressibility transformations and suitably defined pressure-gradient parameters. Through an experimental investigation of an adiabatic turbulent boundary layer at $\mathit{Ma}_{\mathrm{in}}=4$, \citet{lewis1972} found that van Driest-transformed velocity profiles under mild APGs agreed well with low-speed results when compared using a pressure-gradient parameter based on kinematic displacement thickness. More recently, the direct numerical simulations (DNS) of \citet{wenzel2019} showed that the kinematic pressure-gradient parameter $\beta_K$ provides a consistent basis for comparing subsonic and supersonic boundary layers with matched shear-stress and turbulence distributions.

At the configuration level, pressure gradients in numerical simulations are commonly generated along two routes. The first route relies on curved geometries, such as concave walls or compression ramps \citep{donovan1994,sun2019,nicholson2024}, where streamwise pressure recovery may be accompanied by streamline curvature, centrifugal or G\"ortler-type instabilities, shock waves and possible corner separation. Although highly relevant to practical aerodynamic surfaces, these compounded geometry-induced effects obscure attribution when the objective is to isolate pure pressure-gradient mechanisms. The second route prescribes the streamwise pressure gradient over a flat plate through upper-boundary conditions \citep{bobke2017,pozuelo2022,wenzel2019,wenzel2021}. Eliminating wall curvature allows pure APG effects to be examined directly, but makes the simulation setup substantially more demanding, especially in high-speed compressible flows governed by inclined compression and expansion wave systems. Following the conventional approach in incompressible APG simulations of prescribing a power-law streamwise velocity along the upper boundary \citep{townsend1976,bobke2017}, \citet{wenzel2019} realized quasi-equilibrium flat-plate APG DNS up to an inlet Mach number of $2.00$, establishing a benchmark database for subsonic and moderate-supersonic boundary layers and their outer self-similarity \citep{gibis2019}. Related flat-wall efforts include compression-wave generators designed by tracing characteristics \citep{wang2019}, wind-tunnel flat-plate compression \citep{wen2023} and outer volumetric source terms \citep{ceci2026}. Extending the second route to higher Mach numbers ($\mathit{Ma}_{\mathrm{in}}\approx 6$) introduces two closely related difficulties. Shallow Mach angles force compression waves from the upper boundary to propagate obliquely over long streamwise distances while interacting with the evolving displacement surface, rendering vertically uniform outer-flow prescriptions inaccurate and prone to spurious shocks or wave reflections. At the same time, a realistic, rapidly equilibrating turbulent inflow is required to keep the upstream adjustment length tractable. A primary methodological contribution of the present study is to realize this flat-plate route at high Mach number by combining the compressible equivalent boundary-layer (CEBL) inflow method of \citet{li2024}, a supersonic method-of-characteristics (MOC) reverse-design procedure for the inviscid external compression field, and generalized characteristic relaxation at the upper boundary \citep{thompson1987,poinsot1992,pirozzoli2013a}, thereby achieving shock-free, quasi-equilibrium flat-plate APG DNS up to $\mathit{Ma}_{\mathrm{in}}=5.86$.

A central physical question at high Mach numbers is how strong thermodynamic compression alters the spatial growth of an APG turbulent boundary layer. In incompressible and low-supersonic APG flows, deceleration generally thickens the boundary layer and induces outward mean wall-normal motion across most of the layer. In the supersonic cases of \citet{wenzel2019}, the sonic line also moves away from the wall. Under isentropic compression, however, the fractional density rise for a given small fractional decrease in external velocity scales with the square of the local Mach number. At high Mach numbers even a modest deceleration can thus lead to a severalfold increase in density and reverse the familiar geometric thickening of an APG boundary layer \citep{spina1994physics}. Since both the outer streamlines and the boundary-layer edge may then approach the wall, the change in thickness alone gives little indication of how much fluid crosses the edge. The mass-flow thickness introduced in classical entrainment methods \citep{head1958,green1972} provides a means of relating this influx to the geometric development of the layer and of distinguishing the effects of external compression from those of changes in the mass-flux profile.

This compressive spatial development directly challenges established scaling descriptions for the mean velocity and Reynolds stresses. In thickening incompressible and moderate-supersonic APG layers, outer velocity-defect self-similarity and Reynolds-stress normalizations must account for enhanced outer shear and large-defect wake growth, as established in incompressible studies \citep{gungor2016,maciel2018} and extended to compressible APG boundary layers by \citet{gibis2019}. Whether an APG boundary layer that is thinning downstream while its friction Reynolds number increases can still maintain streamwise velocity-defect similarity, and which outer velocity scale best captures that invariance, remain open questions. Closer to the wall, steep wall-normal density and viscosity gradients have motivated a wide range of mean-velocity transformations, from the classical density-weighted formulation of \citet{van1951turbulent} to more recent semi-local, data-driven and total-stress-based mappings \citep[e.g.][]{trettel2016,volpiani2020,griffin2021,zhang2026}. The residual sensitivity of such transformations to APG strength has previously been assessed primarily at $\mathit{Ma}\le 2.00$ by \citet{bai2022compressible}. For the second-order statistics, geometric thinning in wall-bounded flows is often associated with favourable pressure gradients (FPGs) and turbulence attenuation, whereas high-Mach-number APG compression combines cross-sectional contraction with adverse pressure forcing and rapid Reynolds-number growth. Of particular interest is whether the local hybrid stress scale of \citet{romero2022scaling} can collapse the outer Reynolds stresses across these regimes. This scale adds the pressure-gradient contribution $y\,\mathrm{d}p_e/\mathrm{d}x$ to the wall shear stress $\tau_w$, where $p_e$ is the edge pressure and $x$ and $y$ are the streamwise and wall-normal coordinates \citep[see also][]{gomez2025}.

The effects of compressive thinning on wall friction and thermal transport also warrant examination. Streamwise compression continuously raises the edge static temperature relative to the adiabatic wall temperature, increasing the wall-to-edge density ratio $\rho_w/\rho_e$ as the Reynolds number grows. This evolving density ratio competes directly with kinematic friction decay in shaping the streamwise trajectory of the skin-friction coefficient $c_f$ with the momentum-thickness Reynolds number $\mathit{Re}_\theta$, raising the question of whether the compressibility mapping of \citet{van1956} combined with the incompressible APG correction of \citet{vinuesa2017} can still unify the friction law under strong compression. From a dynamical perspective, the mean-kinetic-energy decomposition of \citet{renard2016}, extended to compressible boundary layers by \citet{li2019}, provides a direct way to quantify how the contributions of viscous dissipation and turbulent production to skin friction evolve as the boundary layer thins. Since the Reynolds shear stress also enters the leading-order balance between outward heat transport and inward mechanical shear work in an adiabatic boundary layer \citep{zhang2013}, its scaling has a direct bearing on that of the turbulent heat flux. For the mean temperature, it remains to establish whether the generalized Reynolds analogy of \citet{zhang2013} and the reduction in adiabatic recovery factor reported by \citet{wenzel2019} under APGs persist in the presence of strong compression.

The present study addresses these questions using two flat-plate adiabatic DNS datasets spanning distinct compressibility regimes. The power-law simulation at $\mathit{Ma}_{\mathrm{in}}=1.58$ (M2B09) validates the numerical procedure against \citet{wenzel2019} and serves as a conventional thickening APG baseline. The simulation with a characteristic-based external compression field at $\mathit{Ma}_{\mathrm{in}}=5.86$ (M6B16) realizes strong compressive boundary-layer thinning at comparable kinematic pressure-gradient strength. Reference subsonic and supersonic datasets from \citet{wenzel2019} complement the two present simulations in assessing the proposed scalings over a wider range of Mach numbers and pressure gradients. The computational methodology, validation and analysis intervals are detailed in \S~2. Section~3 investigates the two-dimensional flow organization, mass balance across the boundary-layer edge and mechanisms of geometric and sonic-line contraction in M6B16. Section~4 examines the implications of compressive thinning for mean-velocity similarity and transformations, Reynolds-stress scaling, skin friction and thermal transport. Conclusions are summarized in \S~5.

\section{Methodology and simulation setup}\label{sec:method}

The two computations use different prescriptions for the external compression. In M2B09 we specify the streamwise velocity directly, whereas in M6B16 the starting point is a prescribed distribution of the Clauser parameter $\beta$ \citep{clauser1954}, defined in~\eqref{eq:beta_parameters}. We describe the numerical scheme and inflow common to both cases before considering the two prescriptions in \S~\ref{subsec:freestream}.

\subsection{Governing equations and numerical methods}
The governing equations for a compressible ideal Newtonian gas in Cartesian coordinates $(x_1,x_2,x_3)=(x,y,z)$ (streamwise, wall-normal and spanwise, respectively) are
\begin{equation}
\begin{aligned}
    \frac{\partial \rho}{\partial t}+\frac{\partial\rho u_j}{\partial x_j}&=0, \\
    \frac{\partial\rho u_i}{\partial t}+\frac{\partial\rho u_i u_j}{\partial x_j}+\frac{\partial p}{\partial x_i}-\frac{\partial \tau_{i j}}{\partial x_j}&=0, \\
    \frac{\partial \rho E}{\partial t}+\frac{\partial \rho H_t u_j}{\partial x_j}-\frac{\partial\left(\tau_{i j} u_i-q_j\right)}{\partial x_j}&=0,
\end{aligned}
\label{eq:ns}
\end{equation}
with thermodynamic relations
\begin{equation}
    p = \rho R T,\qquad E = c_v T + \tfrac{1}{2}u_i u_i,\qquad H_t = E + p/\rho,
\label{eq:thermodynamic}
\end{equation}
where $u_i=(u,v,w)$ is the velocity vector, $\rho$ is the density, $p$ is the static pressure, $T$ is the static temperature, $R$ is the specific gas constant, and $c_v$ and $c_p$ are the specific heats at constant volume and pressure, respectively, with $\gamma=c_p/c_v=1.4$. Here $E$ and $H_t$ denote specific total energy and total enthalpy. The viscous stress tensor and conductive heat-flux vector are
\begin{equation}
    \tau_{ij} = \mu \left( \frac{\partial u_i}{\partial x_j} + \frac{\partial u_j}{\partial x_i} - \frac{2}{3}\frac{\partial u_k}{\partial x_k}\delta_{ij} \right),\qquad q_j = -\kappa \frac{\partial T}{\partial x_j},
\label{eq:constitutive}
\end{equation}
where $\delta_{ij}$ is the Kronecker delta, the dynamic viscosity $\mu(T)$ obeys Sutherland's law, and the thermal conductivity is $\kappa=c_p\mu/\mathit{Pr}$ with molecular Prandtl number $\mathit{Pr}=0.72$. Throughout this paper, $\bar{\varphi}$ and $\varphi'$ denote the Reynolds mean and fluctuation of a variable $\varphi$, while $\tilde{\varphi}=\overline{\rho\varphi}/\bar{\rho}$ and $\varphi''$ denote its Favre (mass-weighted) mean and fluctuation.

Both simulations use OpenCFD-SC \citep{li2010}, previously validated for high-speed wall turbulence by \citet{yu2021} and \citet{li2024}. For the convective fluxes a modified Jameson sensor \citep{swanson1992} controls the transition between a linear upwind scheme and a weighted essentially non-oscillatory (WENO) scheme \citep{jiang1996}, both of seventh order. We use sixth-order central differences for the viscous terms and a third-order total-variation-diminishing Runge--Kutta scheme for time advancement.

\subsection{Inflow turbulence generation method}\label{subsec:inflow}
In the CEBL method of \citet{li2024}, turbulence develops in a short auxiliary domain with streamwise periodicity. To allow for the streamwise growth of the mean boundary layer in this domain, source terms are obtained from the Reynolds-averaged Navier--Stokes equations,
\begin{equation}
\begin{aligned}
    M &= \frac{\partial \bar{\rho}\tilde{u}}{\partial x} = -\frac{\partial \bar{\rho}\tilde{v}}{\partial y}, \\
    F &= \frac{\partial \bar{\rho}\tilde{u}\tilde{u}}{\partial x} + \frac{\partial \bar{p}}{\partial x} = -\frac{\partial \bar{\rho}\tilde{u}\tilde{v}}{\partial y} + \frac{\partial}{\partial y}\left( \bar{\mu}\frac{\partial \tilde{u}}{\partial y} - \bar{\rho}\widetilde{u''v''} \right), \\
    Q &= \frac{\partial \bar{\rho}\tilde{H}_t\tilde{u}}{\partial x} = -\frac{\partial \bar{\rho}\tilde{H}_t\tilde{v}}{\partial y} + \frac{\partial}{\partial y}\left( \bar{\mu}\tilde{u}\frac{\partial \tilde{u}}{\partial y} - \bar{\rho}\tilde{u}\widetilde{u''v''} + \kappa\frac{\partial \tilde{T}}{\partial y} - \bar{\rho}c_p\widetilde{T''v''} \right).
\end{aligned}
\label{eq:conservbl}
\end{equation}
Here $M$, $F$ and $Q$ are the streamwise gradients of the mass, momentum and total-enthalpy fluxes, respectively. Retaining $\partial\bar p/\partial x$ in $F$ allows for the pressure gradient at the inlet. The mean profiles required to evaluate the source terms are estimated from existing DNS \citep{zhang2018,wenzel2019} or from equilibrium closures \citep{wu2017a}. A sequence of cross-stream planes extracted from the auxiliary computation supplies the time-dependent inflow to the main domain.

\subsection{Design of the external compression field}\label{subsec:freestream}

\subsubsection{Power-law prescription}
At the lower Mach number the external velocity varies little in the wall-normal direction over the height of the domain. We prescribe its streamwise variation by the power law \citep{townsend1976,wenzel2019}
\begin{equation}
    U_e(x) = U_{e,s}\left(\frac{x-x_0}{x_s-x_0}\right)^m,
    \label{eq:power_law}
\end{equation}
where $x_0$ is the virtual origin and $U_{e,s}$ the velocity at the reference station $x_s$. For $x>x_0$, a negative exponent $m$ gives a decelerating flow. Assuming quasi-one-dimensional flow with constant total enthalpy and entropy, we obtain the wall-normal velocity at the upper boundary $y=L_y$ from continuity and the external temperature and pressure from the isentropic relations,
\begin{equation}
\begin{aligned}
    v_{\mathrm{top}}(x) &= -\frac{L_y}{\rho_e(x)}\frac{\mathrm{d}}{\mathrm{d}x}\left[\rho_e(x)U_e(x)\right],\\
    T_e(x) &= T_{e,s}+\frac{U_{e,s}^2-U_e^2(x)}{2c_p},\\
    p_e(x) &= p_{e,s}\left[\frac{T_e(x)}{T_{e,s}}\right]^{\gamma/(\gamma-1)}.
\end{aligned}
\label{eq:power_states}
\end{equation}

\subsubsection{Characteristic-based reverse design}
The power-law prescription~\eqref{eq:power_law} originates from incompressible equilibrium boundary-layer theory and assumes weak wall-normal variation across the outer inviscid region. At high Mach numbers, shallow Mach angles and oblique compression waves invalidate this quasi-one-dimensional approximation, making a direct power-law prescription at $y=L_y$ inaccurate for targeting a prescribed pressure-gradient distribution at the boundary-layer edge. We therefore adopt a characteristic-based reverse-design method that first specifies the desired compression along the boundary layer and then traces where the corresponding waves must enter the domain at $y=L_y$. For a prescribed design Clauser parameter $\beta_d(x)$, the integral estimate in Appendix~\ref{app:A} gives the displacement thickness $\delta^*(x)$ and the edge Mach number. Taking $y=\delta^*(x)$ as the effective wall of the inviscid flow fixes the local flow angle $\alpha=\tan^{-1}(\mathrm{d}\delta^*/\mathrm{d}x)$. With these data we construct the external flow by the method of characteristics \citep{shapiro1953}. The no-slip wall in the DNS remains at $y=0$.

\begin{figure}
    \centering
    \includegraphics[width=\columnwidth]{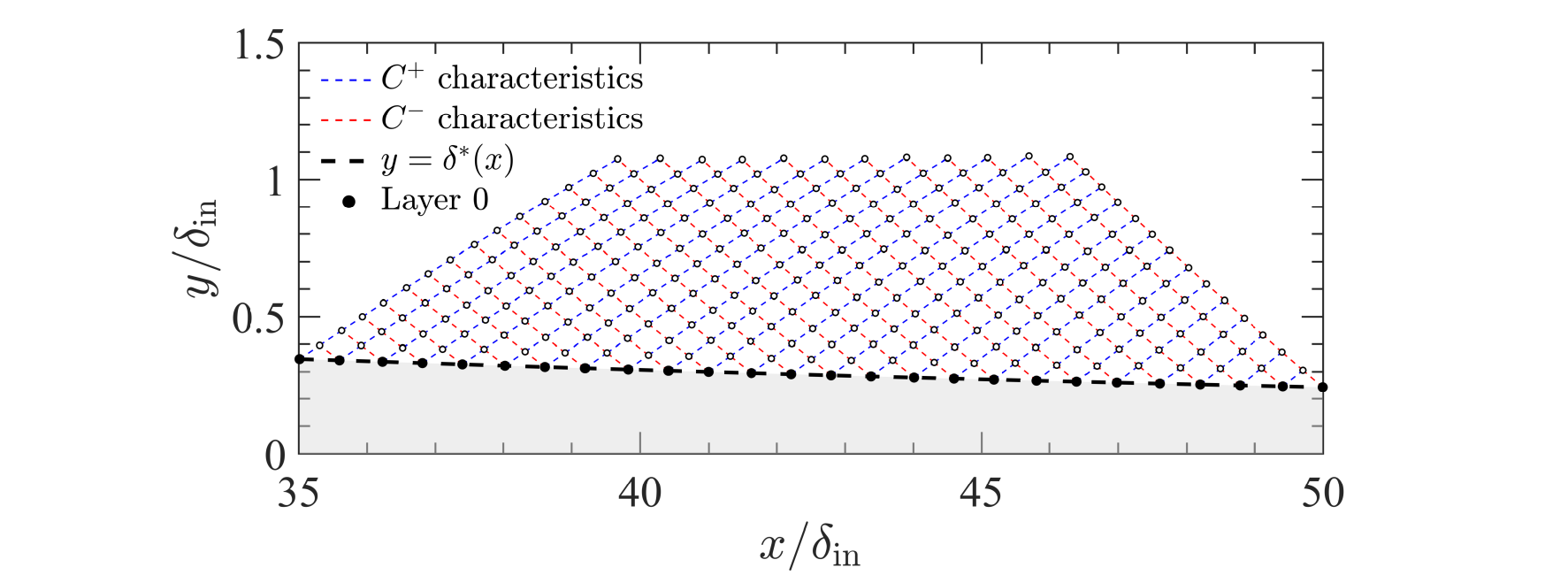}
    \captionsetup{justification=raggedright}
    \caption{Schematic of the supersonic MOC reverse-design framework mapping the effective displacement surface $y=\delta^*(x)$ to the fixed upper computational boundary $y=L_y$.}
    \label{Fig:moc}
\end{figure}

With Mach angle $\phi=\sin^{-1}(1/\mathit{Ma})$, the left- and right-running characteristics and their Riemann invariants are
\begin{equation}
\begin{aligned}
    C^+:\quad \frac{\mathrm{d}y}{\mathrm{d}x}&=\tan(\alpha+\phi), & R^+&=\alpha-\nu(\mathit{Ma}),\\
    C^-:\quad \frac{\mathrm{d}y}{\mathrm{d}x}&=\tan(\alpha-\phi), & R^-&=\alpha+\nu(\mathit{Ma}),
\end{aligned}
\label{eq:moc_characteristics}
\end{equation}
where $\nu(\mathit{Ma})$ is the Prandtl--Meyer function,
\begin{equation}
    \nu(\mathit{Ma})=
    \sqrt{\frac{\gamma+1}{\gamma-1}}
    \tan^{-1}\sqrt{\frac{\gamma-1}{\gamma+1}(\mathit{Ma}^2-1)}
    -\tan^{-1}\sqrt{\mathit{Ma}^2-1}.
\end{equation}
At each intersection of two characteristics we recover $\alpha=(R^++R^-)/2$ and $\nu=(R^--R^+)/2$, invert the Prandtl--Meyer function by Newton iteration and compute the thermodynamic state from the inlet stagnation conditions. Repeating this construction outwards from the displacement surface gives the characteristic net in figure~\ref{Fig:moc}. Interpolation along $y=L_y$ then supplies the target state at the upper boundary. Upstream of the first $C^+$ wave we retain the uniform inlet flow.

\subsection{Boundary conditions}\label{subsec:bc}
Only the incoming characteristics at $y=L_y$ are prescribed. To separate these from outgoing disturbances we write~\eqref{eq:ns} in characteristic form in the wall-normal direction \citep{thompson1987,poinsot1992},
\begin{equation}
    \frac{\partial \boldsymbol{U}}{\partial t}
    +\boldsymbol{R}_{y}\boldsymbol{\varLambda}_{y}^+\boldsymbol{L}_{y}\frac{\partial \boldsymbol{U}}{\partial y}
    +\boldsymbol{R}_{y}\boldsymbol{\varLambda}_{y}^-\boldsymbol{L}_{y}\frac{\partial \boldsymbol{U}}{\partial y}
    =\boldsymbol{C},
    \label{eq:character}
\end{equation}
where $\boldsymbol U=[\rho,\rho u,\rho v,\rho w,\rho E]^T$ and $\boldsymbol C$ contains the transverse convective and viscous terms. The left and right eigenvector matrices are $\boldsymbol L_y$ and $\boldsymbol R_y$, respectively. With $c$ the local speed of sound, the positive and negative parts of $\boldsymbol{\varLambda}_y=\mathrm{diag}(v-c,v,v,v,v+c)$ are denoted by $\boldsymbol{\varLambda}_y^+$ and $\boldsymbol{\varLambda}_y^-$. In the region of compression $-c<v<0$, so that four modes enter the domain and one acoustic mode leaves it. Following \citet{pirozzoli2013a}, we relax the incoming modes towards the target state $\boldsymbol V_{\mathrm{target}}$,
\begin{equation}
    \frac{\partial \boldsymbol{U}}{\partial t}
    +\boldsymbol{R}_{y}\boldsymbol{\varLambda}_{y}^+\boldsymbol{L}_{y}\frac{\partial \boldsymbol{U}}{\partial y}
    +\boldsymbol{R}_{y}\boldsymbol{\varLambda}_{y}^-\boldsymbol{L}_{y}\boldsymbol{P}
    \frac{\boldsymbol{V}_{\mathrm{target}}-\boldsymbol{V}_{\mathrm{bound}}}{\Delta y_{\mathrm{bound}}}
    =\boldsymbol{C},
    \label{eq:relaxation}
\end{equation}
where $\boldsymbol V=[\rho,u,v,w,p]^T$, $\boldsymbol P=\partial\boldsymbol U/\partial\boldsymbol V$ and $\Delta y_{\mathrm{bound}}$ is the wall-normal grid spacing at the upper boundary. We relax $u$, $v$, $w$ and $p$ to their target values and extrapolate $\rho$ from the interior. At the plate we impose no slip and zero heat flux ($\partial T/\partial y=0$), periodic boundary conditions are applied in the spanwise direction, and a sponge zone upstream of the outflow damps reflections.

\subsection{Simulation parameters, validation and analysis intervals}\label{subsec:analysis_data}
Table~\ref{tab:simulation_summary}(\textit{b}) gives the domain lengths $(L_x,L_y,L_z)$ and the corresponding numbers of grid points $(N_x,N_y,N_z)$. Lengths are referred to the nominal inlet thickness $\delta_{\mathrm{in}}$. For M2B09, setting $m=-0.42$ and $x_0=-117.2\delta_{\mathrm{in}}$ in~\eqref{eq:power_law} gives an APG comparable to the strongest supersonic APG of \citet{wenzel2019}. For M6B16 we allow the inflow to develop initially at zero pressure gradient (ZPG) and then increase $\beta_d$ smoothly to a constant value according to
\begin{equation}
    \beta_d(x)=\frac{\beta_{d,\max}}{2}
       \left[1+\tanh\left(\frac{x-33\delta_{\mathrm{in}}}{2.25\delta_{\mathrm{in}}}\right)\right],
    \qquad \beta_{d,\max}=1.00.
    \label{eq:beta_design}
\end{equation}
We define the edge $\delta=\delta_{99}$ as the first height at which $\bar u$ reaches $99\%$ of its local maximum over $y$. Subscripts $e$ and $w$ denote edge and wall values, respectively. With $U_e=\bar u(x,\delta)$, $\rho_e=\bar\rho(x,\delta)$ and friction velocity $u_\tau=(\tau_w/\rho_w)^{1/2}$, we use
\begin{equation}
    c_f=\frac{2\tau_w}{\rho_e U_e^2},\qquad
    \mathit{Re}_\tau=\frac{\rho_w u_\tau\delta}{\mu_w},\qquad
    \mathit{Re}_\theta=\frac{\rho_e U_e\theta}{\mu_e},
\end{equation}
where $\theta$ is the momentum thickness and $\mu_w$ and $\mu_e$ are the wall and edge viscosities. The pressure-gradient parameters $\beta$ and $\beta_K$ are defined in~\eqref{eq:beta_parameters}.

Single-station profile comparisons use $\mathit{Re}_\tau=800$ for both simulations, corresponding to $x/\delta_{\mathrm{in}}=21.6$ ($\mathit{Ma}_e=1.40$, $\beta=0.86$, $\beta_K=0.61$) in M2B09 and $x/\delta_{\mathrm{in}}=56.0$ ($\mathit{Ma}_e=4.34$, $\beta=1.69$, $\beta_K=0.54$) in M6B16. Across the retained quasi-equilibrium intervals, the wall-unit grid spacings in table~\ref{tab:simulation_summary}(\textit{b}) use the local viscous length scale $\ell_\nu=\delta/\mathit{Re}_\tau$, with corresponding boundary-layer-edge wall-normal spacings $\Delta_{y,\delta}^+$ spanning $6.64\text{--}7.31$ in M2B09 and $3.51\text{--}7.43$ in M6B16. In both simulations, wall-unit spacings ($\Delta_x^+$, first off-wall point $\Delta_{y,w}^+$, edge spacing $\Delta_{y,\delta}^+$ and uniform spanwise spacing $\Delta_z^+$) satisfy well-resolved DNS criteria for compressible wall turbulence \citep{pirozzoli2011turbulence,wenzel2019}.

\begin{table}
    \centering
    \setlength{\tabcolsep}{3.5pt}
    \textit{(a) Flow parameters over the analysis intervals}\\[6pt]
    \begin{tabular}{lcccccc}
        Case & $x/\delta_{\mathrm{in}}$ & $\mathit{Ma}_e$ & $\mathit{Re}_\tau$ & $\mathit{Re}_\theta$ & $\beta$ & $\beta_K$ \\[4pt]
        M2B09 & $14.6\text{--}31.4$ & $1.45\text{--}1.35$ & $698\text{--}924$ & $3059\text{--}4022$ & $0.84\text{--}0.96$ & $0.59\text{--}0.69$ \\[2pt]
        M6B16 & $40.0\text{--}65.0$ & $5.02\text{--}4.02$ & $495\text{--}1188$ & $8089\text{--}15049$ & $1.49\text{--}1.93$ & $0.46\text{--}0.60$
    \end{tabular}\\[12pt]
    \textit{(b) Computational domains and grid resolution}\\[6pt]
    \begin{tabular}{lcccccc}
        Case & $\mathit{Ma}_{\mathrm{in}}$ & $(L_x\times L_y\times L_z)/\delta_{\mathrm{in}}$ & $N_x\times N_y\times N_z$ & $\Delta_x^+$ & $\Delta_{y,w}^+$ & $\Delta_z^+$ \\[4pt]
        M2B09 & 1.58 & $40\times4\times5.8$ & $2240\times240\times600$ & $7.68\text{--}8.04$ & $0.66\text{--}0.69$ & $5.08\text{--}5.32$ \\[2pt]
        M6B16 & 5.86 & $70\times3\times3.0$ & $5876\times280\times950$ & $6.45\text{--}7.09$ & $0.67\text{--}0.72$ & $1.47\text{--}5.22$
    \end{tabular}
    \captionsetup{justification=raggedright}
    \caption{Summary of the present DNS cases: (\textit{a}) flow parameter ranges over the quasi-equilibrium APG intervals and (\textit{b}) numerical setup.}
    \label{tab:simulation_summary}
\end{table}

\begin{figure}
    \centering
    \includegraphics[width=\columnwidth]{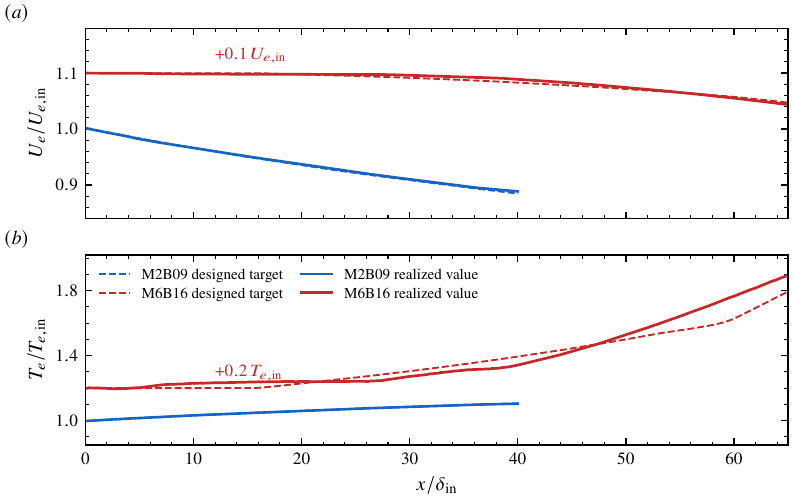}
    \captionsetup{justification=raggedright}
    \caption{Streamwise distributions of the designed external target states (dashed) and realized DNS boundary-layer-edge states (solid) for (\textit{a}) streamwise velocity $U_e/U_{e,\mathrm{in}}$ and (\textit{b}) static temperature $T_e/T_{e,\mathrm{in}}$. Curves for M6B16 are shifted vertically by $+0.1\,U_{e,\mathrm{in}}$ and $+0.2\,T_{e,\mathrm{in}}$ for clarity.}
    \label{Fig:top}
\end{figure}

As shown in figure~\ref{Fig:top}, the fluid decelerates and heats up smoothly along the edge in both computations. The difference between the target values at $y=L_y$ and those attained at $y=\delta$ is to be expected. The outer flow varies with height, and the actual displacement of the external streamlines depends on the developing viscous layer \citep{wenzel2019,pozuelo2022}. We therefore use local reference values extracted from the DNS in all subsequent normalizations.

\begin{figure}
    \centering
    \includegraphics[width=\columnwidth]{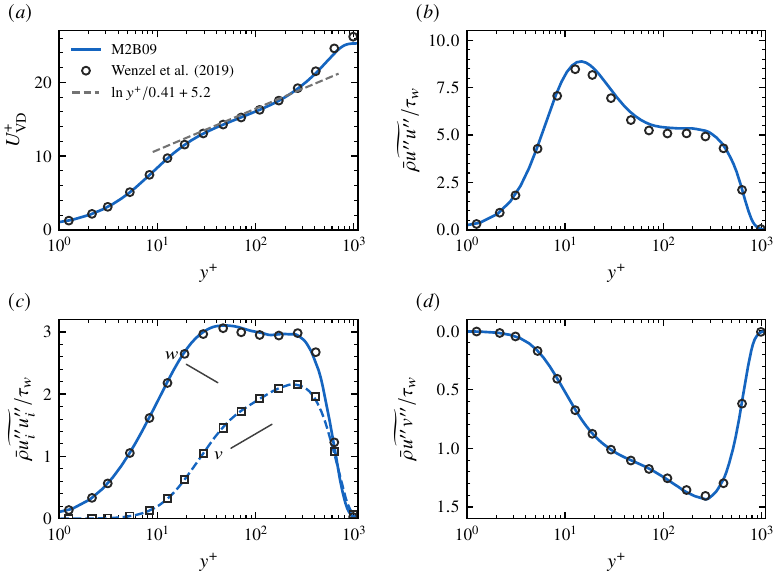}
    \captionsetup{justification=raggedright}
    \caption{Validation of M2B09 (solid and dashed blue lines) against the supersonic APG DNS of \citet{wenzel2019} (open symbols) at $\mathit{Re}_\tau=800$: (\textit{a}) van Driest-transformed mean velocity $U_{\mathrm{VD}}^+$, (\textit{b}) streamwise normal stress $\bar{\rho}\widetilde{u''u''}/\tau_w$, (\textit{c}) spanwise ($w$, solid/circles) and wall-normal ($v$, dashed/squares) normal stresses $\bar{\rho}\widetilde{u_i''u_i''}/\tau_w$, and (\textit{d}) Reynolds shear stress $\bar{\rho}\widetilde{u''v''}/\tau_w$.}
    \label{Fig:verify}
\end{figure}

For comparison with the supersonic APG simulation of \citet{wenzel2019} we choose the station at $\mathit{Re}_\tau=800$ in each flow. The edge Mach numbers are then $1.40$ in M2B09 and $1.38$ in the reference case, with $\beta=0.86$ and $1.03$, respectively. As shown in figure~\ref{Fig:verify}, both the van Driest transformed velocity and the four density-weighted Reynolds stresses agree closely throughout the layer.

Excluding the inflow adjustment and the downstream sponge leaves $14.6\le x/\delta_{\mathrm{in}}<31.4$ in M2B09 and $40.0<x/\delta_{\mathrm{in}}<65.0$ in M6B16 for the analysis, as summarized in table~\ref{tab:simulation_summary}(\textit{a}). In computing the displacement and momentum thicknesses $\delta^*$ and $\theta$ and their kinematic counterparts $\delta_K^*$ and $\theta_K$, we take the reference state at the upper integration limit $y=1.5\delta$, as justified in Appendix~\ref{app:integral_thickness}. Unless specified otherwise, blue and red denote M2B09 and M6B16, respectively, while the reference data of \citet{wenzel2019} are shown as grey solid lines for $\mathit{Ma}_{\mathrm{in}}=2.00$ ($-0.18\le\beta_K\le0.69$) and grey dash-dotted lines for $\mathit{Ma}_{\mathrm{in}}=0.50$ ($0\le\beta_K\le1.05$), with darker shades indicating larger $\beta_K$.

\begin{figure}
    \centering
    \includegraphics[width=\columnwidth]{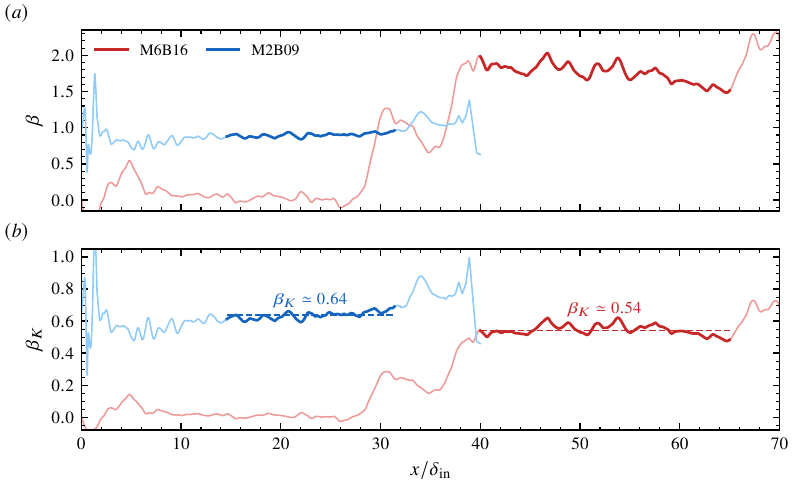}
    \captionsetup{justification=raggedright}
    \caption{Streamwise evolution of (\textit{a}) the compressible Clauser parameter $\beta$ and (\textit{b}) the kinematic pressure-gradient parameter $\beta_K$ for M2B09 (blue) and M6B16 (red). Darker coloured segments mark the retained quasi-equilibrium analysis intervals ($14.6\le x/\delta_{\mathrm{in}}<31.4$ for M2B09; $40.0<x/\delta_{\mathrm{in}}<65.0$ for M6B16), lighter thin lines show upstream adjustment and outlet sponge regions, and dashed lines in (\textit{b}) indicate the mean plateau levels.}
    \label{Fig:beta}
\end{figure}

Following \citet{wenzel2019} and \citet{gibis2019}, we identify quasi-equilibrium intervals by the approximate constancy of the kinematic pressure-gradient parameter $\beta_K$. Figure~\ref{Fig:beta} compares it with the compressible Clauser parameter $\beta$,
\begin{equation}
    \beta=\frac{\delta^*}{\tau_w}\frac{\mathrm{d}p_e}{\mathrm{d}x},\qquad
    \beta_K=\frac{\delta_K^*}{\tau_w}\frac{\mathrm{d}p_e}{\mathrm{d}x},\qquad
    \frac{\beta_K}{\beta}=\frac{\delta_K^*}{\delta^*},
    \label{eq:beta_parameters}
\end{equation}
where the ratio $\delta_K^*/\delta^*$ removes the density weighting of the displacement thickness. The mean plateau values of $\beta_K$ are $0.64$ for M2B09 and $0.54$ for M6B16. The latter closely matches case $\mathit{cAPG}_{\beta_K=0.55}$ ($\mathit{Ma}_{\mathrm{in}}=2.00$) of \citet{wenzel2019}, which we use below to compare the spatial development at comparable kinematic pressure-gradient strength.

\section{Mean flow field and compressive boundary-layer thinning}\label{sec:Mach}
\begin{figure}
    \centering
    \includegraphics[width=\columnwidth]{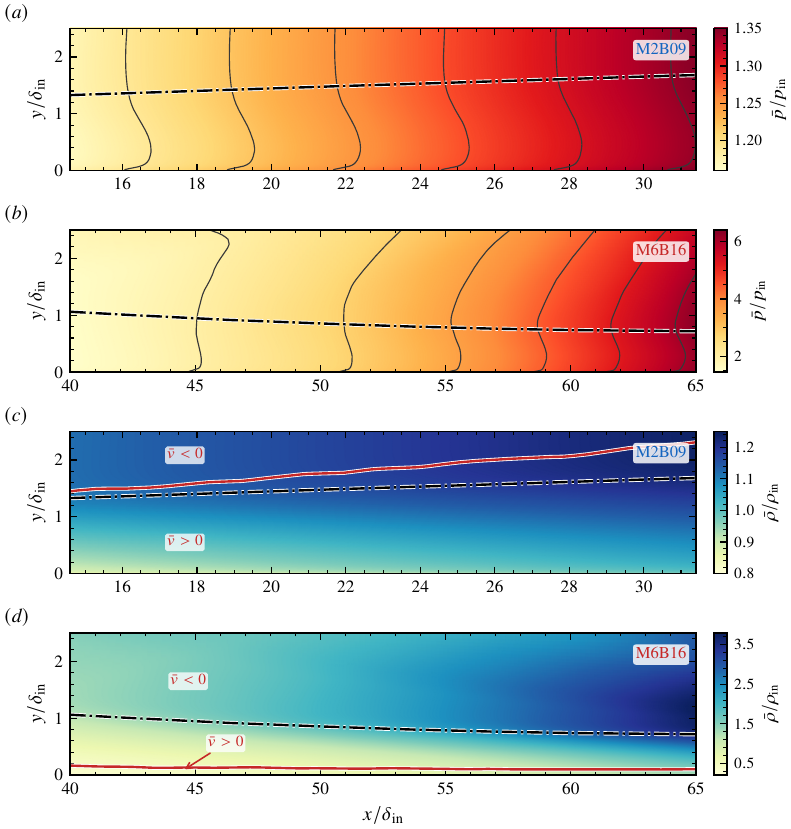}
    \captionsetup{justification=raggedright}
    \caption{Time-averaged two-dimensional flow organization over the quasi-equilibrium APG intervals of M2B09 ($14.6\le x/\delta_{\mathrm{in}}\le 31.4$; \textit{a},\textit{c}) and M6B16 ($40.0\le x/\delta_{\mathrm{in}}\le 65.0$; \textit{b},\textit{d}): (\textit{a},\textit{b}) distribution of time-averaged static pressure $\bar{p}/p_{\mathrm{in}}$ with constant-pressure contour lines (solid grey) and boundary-layer edge $\delta(x)$ (dash-dotted black); (\textit{c},\textit{d}) time-averaged density $\bar{\rho}/\rho_{\mathrm{in}}$ overlaid with $\delta(x)$ (dash-dotted black) and the zero wall-normal velocity locus $\bar{v}=0$ (solid red), separating the wallward ($\bar{v}<0$) and outward ($\bar{v}>0$) mean-flow regions.}
    \label{Fig:mean_fields}
\end{figure}

At moderate supersonic Mach numbers, \citet{wenzel2019} observed that an APG turns the mean flow towards the wall outside the boundary layer while the wall-normal velocity remains positive across nearly the entire boundary-layer thickness. A similar flow pattern is observed in M2B09, where the $\bar{v}=0$ locus lies above the boundary-layer edge in figure~\ref{Fig:mean_fields}(\textit{c}). In M6B16, by contrast, this locus shifts deep inside the boundary layer, leaving the mean flow directed towards the wall across most of the layer in figure~\ref{Fig:mean_fields}(\textit{d}). This marked difference is driven by the much stronger thermodynamic compression at high Mach number, as reflected in the mean pressure and density distributions in figures~\ref{Fig:mean_fields}(\textit{a},\textit{b}) and~\ref{Fig:mean_fields}(\textit{c},\textit{d}): across the quasi-equilibrium interval, the edge pressure and density rise by only $14.8\%$ and $10.6\%$ in M2B09, respectively, compared with $314.8\%$ and $189.4\%$ in M6B16.

\begin{figure}
    \centering
    \includegraphics[width=\columnwidth]{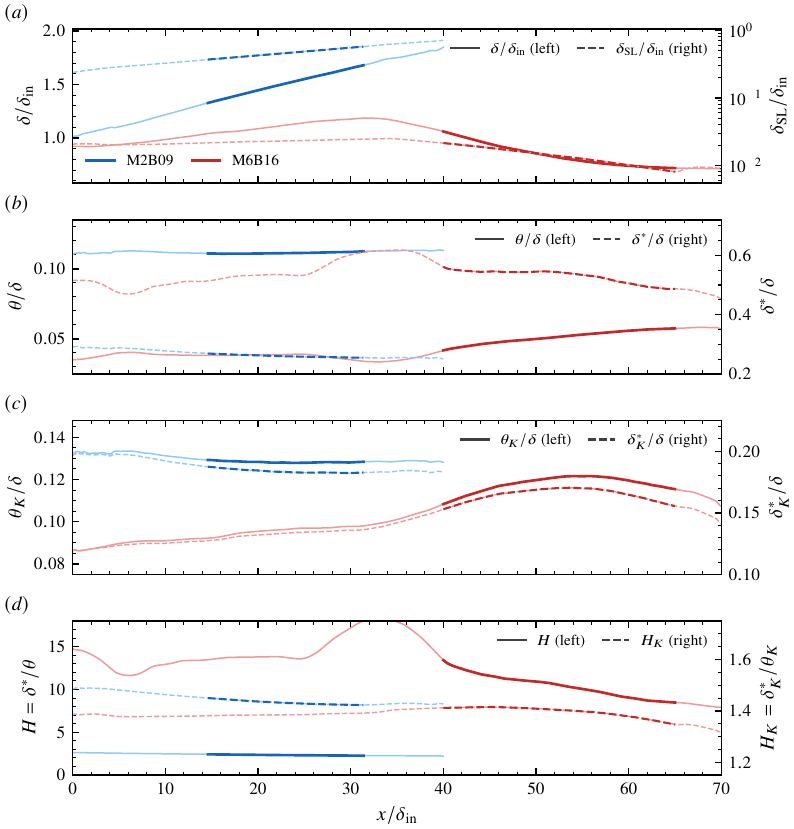}
    \captionsetup{justification=raggedright}
    \caption{Streamwise development of boundary-layer thicknesses, local integral-thickness ratios and shape factors for M2B09 (blue) and M6B16 (red), with upstream adjustment and outlet sponge segments shown as lighter thin lines of the respective colours: (\textit{a}) boundary-layer thickness $\delta/\delta_{\mathrm{in}}$ (solid, left axis) and mean sonic-line height $\delta_{\mathrm{SL}}/\delta_{\mathrm{in}}$ (dashed, right logarithmic axis); (\textit{b}) compressible integral-thickness ratios $\theta/\delta$ (solid, left axis) and $\delta^*/\delta$ (dashed, right axis); (\textit{c}) kinematic integral-thickness ratios $\theta_K/\delta$ (solid, left axis) and $\delta_K^*/\delta$ (dashed, right axis); and (\textit{d}) compressible shape factor $H=\delta^*/\theta$ (solid, left axis) and kinematic shape factor $H_K=\delta_K^*/\theta_K$ (dashed, right axis).}
    \label{Fig:scales_evol}
\end{figure}

With the wallward motion extending so far into the layer in M6B16, both the edge and the sonic line approach the plate, as shown in figure~\ref{Fig:scales_evol}(\textit{a}). The thickness $\delta/\delta_{\mathrm{in}}$ falls from $1.06$ to $0.72$, and the height $\delta_{\mathrm{SL}}$ at which the mean Mach number reaches unity decreases by more than $60\%$. In M2B09 the sonic line rises slightly as $\delta/\delta_{\mathrm{in}}$ increases from $1.33$ to $1.68$. A decrease in thickness of the magnitude found in M6B16 would ordinarily be associated with strong acceleration and a tendency toward relaminarization in incompressible FPG flows \citep{jones1972some,spalart1986numerical,warnack1998effects}. However, for the supersonic flow considered here, the external stream is decelerating and no relaminarization occurs; instead, $\mathit{Re}_\tau$ increases from $495$ to $1188$ and $\mathit{Re}_\theta$ from $8089$ to $15049$.

It is also instructive to compare how much of the local thickness is accounted for by the displacement and momentum thicknesses, as presented in figure~\ref{Fig:scales_evol}(\textit{b}). Writing $\eta=y/\delta$ and denoting the reference velocity and density at $h=1.5\delta$ by $U_h=\bar u(x,h)$ and $\rho_h=\bar\rho(x,h)$, we have
\begin{equation}
    \frac{\delta^*}{\delta}=\int_0^{1.5}\left(1-\frac{\bar{\rho}\bar{u}}{\rho_h U_h}\right)\mathrm{d}\eta,\qquad
    \frac{\theta}{\delta}=\int_0^{1.5}\frac{\bar{\rho}\bar{u}}{\rho_h U_h}\left(1-\frac{\bar{u}}{U_h}\right)\mathrm{d}\eta.
    \label{eq:integral_ratios}
\end{equation}
Near the adiabatic wall of M6B16, $\bar\rho/\rho_h$ is small. Fluid in this part of the layer consequently makes a large contribution to the displacement thickness but contributes little to the momentum deficit. This accounts for the large $\delta^*/\delta$ and small $\theta/\delta$ relative to M2B09. As the external stream heats up downstream, $T_w/T_e$ falls and the density contrast diminishes. Accordingly, $\delta^*/\delta$ decreases and $\theta/\delta$ increases, reducing the shape factor $H=\delta^*/\theta$ from $13.42$ to $8.48$. In M2B09, $H$ varies only between $2.26$ and $2.42$. Omitting the density weighting from~\eqref{eq:integral_ratios} brings the two cases remarkably close together in figure~\ref{Fig:scales_evol}(\textit{c},\textit{d}). In particular, the kinematic shape factor $H_K=\delta_K^*/\theta_K$ lies between $1.35$ and $1.42$ in M6B16 and between $1.42$ and $1.45$ in M2B09. Similar behaviour has been reported at lower Mach numbers by \citet{wenzel2019} and \citet{gibis2019} for flows at comparable $\beta_K$, and the present results show that this kinematic similarity continues to hold at high Mach number even when the boundary layer is contracting downstream.

\begin{figure}
    \centering
    \includegraphics[width=\columnwidth]{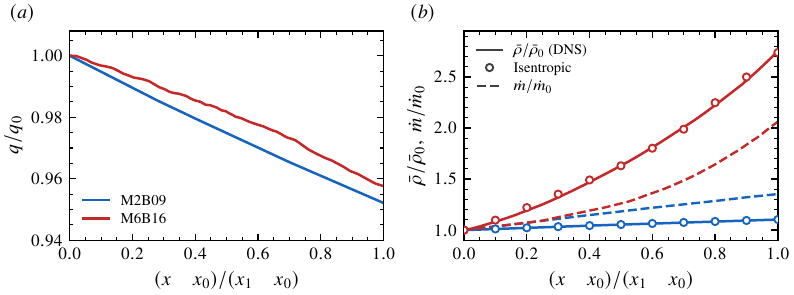}
    \captionsetup{justification=raggedright}
    \caption{Outer-stream velocity deceleration, isentropic density amplification and boundary-layer mass-flux growth across the quasi-equilibrium APG intervals ($x_0$ to $x_1$: $14.6\text{--}31.4\,\delta_{\mathrm{in}}$ for M2B09; $40.0\text{--}65.0\,\delta_{\mathrm{in}}$ for M6B16): (\textit{a}) normalized outer-stream flow speed $q/q_0$ along $y=1.5\delta$, where $q=(\tilde{u}^2+\tilde{v}^2)^{1/2}$; (\textit{b}) normalized outer-stream mean density $\bar{\rho}/\bar{\rho}_0$ from DNS (solid lines) compared with direct integration of the isentropic relation $\exp(-\int_{x_0}^{x}\mathit{Ma}^2\,\mathrm{d}\ln q)$ (open circles), together with the normalized integrated boundary-layer mass flux $\dot{m}/\dot{m}_0$ (dashed lines), where $\dot{m}=\int_0^\delta\bar{\rho}\tilde{u}\,\mathrm{d}y$.}
    \label{Fig:isentropic_amp}
\end{figure}

Although M6B16 experiences a far larger density rise than M2B09, figure~\ref{Fig:isentropic_amp}(\textit{a}) shows that the fractional decrease in flow speed just outside the boundary layer is actually slightly larger in M2B09. This disparity follows directly from the isentropic relation for the outer-stream speed $q=(\tilde u^2+\tilde v^2)^{1/2}$: combining the Euler equation $\mathrm{d}p=-\rho q\,\mathrm{d}q$ with $\mathrm{d}p=c^2\,\mathrm{d}\rho$ yields $\mathrm{d}\ln\rho=-\mathit{Ma}^2\,\mathrm{d}\ln q$, where $\mathit{Ma}=q/c$. When integrated using the values of $q$ and $\mathit{Ma}$ sampled at $y=1.5\delta$, this relation closely reproduces the measured density in both flows, as shown in figure~\ref{Fig:isentropic_amp}(\textit{b}). At this height the density rises by only $10.3\%$ in M2B09, whereas in M6B16 the $\mathit{Ma}^2$ factor amplifies a $4.2\%$ decrease in speed into a $2.75$-fold rise in density.

\begin{figure}
    \centering
    \includegraphics[width=\columnwidth]{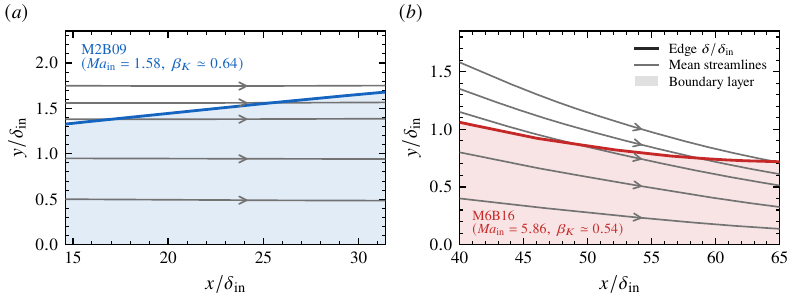}
    \captionsetup{justification=raggedright}
    \caption{Streamwise evolution of the boundary-layer edge $\delta/\delta_{\mathrm{in}}$ (bold solid, bounding the shaded boundary layer $y<\delta$) overlaid with representative mean streamlines (thin solid grey, with arrows indicating flow direction) across the quasi-equilibrium APG intervals of (\textit{a}) M2B09 ($14.6\le x/\delta_{\mathrm{in}}\le 31.4$) and (\textit{b}) M6B16 ($40.0\le x/\delta_{\mathrm{in}}\le 65.0$).}
    \label{Fig:edge_streamline}
\end{figure}

To examine how this density rise affects the mass carried by the boundary layer, figure~\ref{Fig:isentropic_amp}(\textit{b}) also compares the streamwise evolution of the mass flow rate per unit span, $\dot{m}=\int_0^\delta\bar{\rho}\tilde{u}\,\mathrm{d}y$. Despite the geometric contraction of M6B16, the relative increase in $\dot{m}$ is larger than in the thickening layer M2B09. This behaviour is readily understood from the Favre-averaged streamlines in figure~\ref{Fig:edge_streamline}: whereas in M2B09 the boundary-layer edge rises across nearly horizontal streamlines, in M6B16 both the edge and the streamlines slope towards the wall, with the streamlines descending more steeply so that external fluid continues to enter the boundary layer across $y=\delta$.

To relate the influx of fluid to the change in $\delta$, it is convenient to introduce the mass-flow thickness $\Delta_m$ \citep{head1958,green1972}, which represents the thickness of a uniform stream carrying the same mass flow at the edge density and velocity and corresponds to $\delta-\delta^*$ when the displacement thickness is integrated up to $y=\delta$. Denoting its ratio to $\delta$ by $\Phi_m$, we have
\begin{equation}
    \Delta_m=\int_0^\delta\frac{\bar\rho\tilde u}{\rho_e\tilde U_e}\,\mathrm{d}y,
    \qquad \Phi_m=\frac{\Delta_m}{\delta},
    \qquad \dot m=\rho_e\tilde U_e\delta\Phi_m ,
    \label{eq:mass_thickness}
\end{equation}
where $\tilde U_e=\tilde u(x,\delta)$ and $\tilde V_e=\tilde v(x,\delta)$ denote the Favre velocities at the edge. Integrating the mean continuity equation between the impermeable wall and the boundary-layer edge gives
\begin{equation}
    \frac{\mathrm{d}\dot m}{\mathrm{d}x}
    =\rho_e\left(\tilde U_e\frac{\mathrm{d}\delta}{\mathrm{d}x}-\tilde V_e\right)
    \equiv\mathcal E .
    \label{eq:edge_influx}
\end{equation}
It follows that $\mathcal E>0$ whenever the slope $\tilde V_e/\tilde U_e$ of a streamline crossing the edge is less than $\mathrm{d}\delta/\mathrm{d}x$, irrespective of the sign of the latter. Direct integration of~\eqref{eq:edge_influx} reproduces the increase in $\dot{m}$ obtained from profile integration to within $0.19\%$ in M2B09 and $0.31\%$ in M6B16, confirming the accuracy of the edge-influx balance.

To isolate the contribution of influx to the change in thickness, we take the logarithmic derivative of~\eqref{eq:mass_thickness}, substitute~\eqref{eq:edge_influx} and integrate from the first station $x_0$,
\begin{equation}
  \ln\frac{\delta}{\delta_0}=
  \underbrace{\int_{x_0}^x\frac{\mathcal E(s)}{\dot m(s)}\,\mathrm{d}s}_{A_E}
  \underbrace{-\ln\frac{\rho_e}{\rho_{e,0}}}_{A_\rho}
  \underbrace{-\ln\frac{\tilde U_e}{\tilde U_{e,0}}}_{A_U}
  \underbrace{-\ln\frac{\Phi_m}{\Phi_{m,0}}}_{A_\Phi}.
  \label{eq:mass_growth}
\end{equation}
Here a subscript $0$ denotes the value at $x_0$. If the edge properties and the shape of the normalized mass-flux profile were to remain unchanged, the layer would grow at the rate set by the mass influx ($A_E$) alone. Departures from this influx-driven growth are measured by external density variation ($A_\rho$), streamwise deceleration or acceleration ($A_U$) and changes in the fullness of the normalized mass-flux profile ($A_\Phi$).

\begin{figure}
    \centering
    \includegraphics[width=\columnwidth]{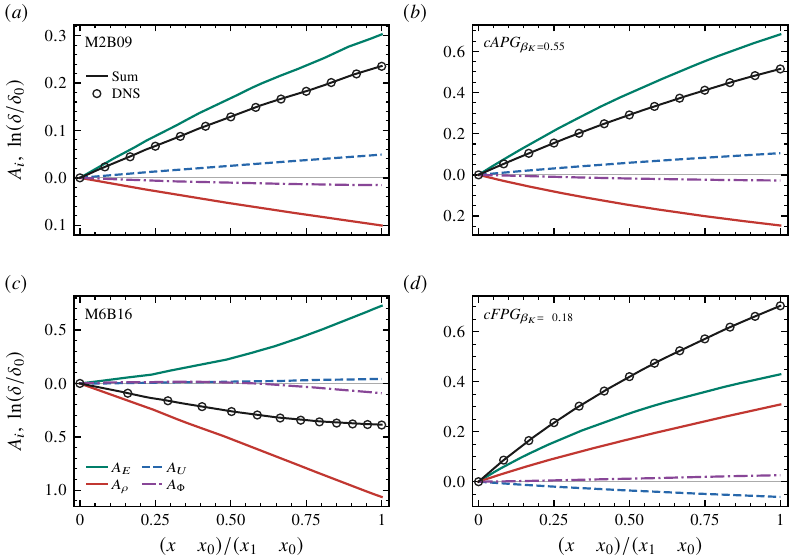}
    \captionsetup{justification=raggedright}
    \caption{Cumulative contributions to the logarithmic change in geometric thickness from~\eqref{eq:mass_growth}. The black line gives their sum and the circles show $\ln(\delta/\delta_0)$ from the DNS. Panels show (\textit{a}) M2B09, (\textit{b}) $\mathit{cAPG}_{\beta_K=0.55}$ of \citet{wenzel2019}, (\textit{c}) M6B16 and (\textit{d}) $\mathit{cFPG}_{\beta_K=-0.18}$ of \citet{wenzel2019}. Each interval extends from $x_0$ to $x_1$.}
    \label{Fig:mass_growth}
\end{figure}

Figure~\ref{Fig:mass_growth} evaluates each term in~\eqref{eq:mass_growth} across M2B09, M6B16 and two $\mathit{Ma}_{\mathrm{in}}=2.00$ reference cases of \citet{wenzel2019}, namely $\mathit{cAPG}_{\beta_K=0.55}$ and $\mathit{cFPG}_{\beta_K=-0.18}$. In all four flows, the sum of the four contributions closely tracks $\ln(\delta/\delta_0)$ obtained directly from the DNS. In M2B09 and $\mathit{cAPG}_{\beta_K=0.55}$ in figures~\ref{Fig:mass_growth}(\textit{a}) and~\ref{Fig:mass_growth}(\textit{b}), external compression offsets only part of the thickening driven by mass influx $A_E$, so the boundary layer continues to grow downstream. Comparing $\mathit{cAPG}_{\beta_K=0.55}$ with M6B16 in figure~\ref{Fig:mass_growth}(\textit{c}) highlights the role of Mach number at matched $\beta_K$: although both layers experience comparable cumulative influx growth, with $A_E$ reaching $0.68$ and $0.73$ at the ends of their respective intervals, the compressive density term $A_\rho$ intensifies from $-0.25$ in $\mathit{cAPG}_{\beta_K=0.55}$ to $-1.06$ in M6B16, exceeding $A_E$ in magnitude by itself. The remaining two terms play secondary roles in M6B16, where the small positive deceleration contribution $A_U$ is more than offset by the negative profile-shape term $A_\Phi$ as the normalized mass-flux profile becomes fuller downstream. Taken together, the nearly threefold rise in edge density allows the M6B16 boundary layer to carry more than twice its upstream mass flow through a cross-section that is $32.3\%$ thinner. By contrast, in $\mathit{cFPG}_{\beta_K=-0.18}$ in figure~\ref{Fig:mass_growth}(\textit{d}), both edge terms reverse sign, so that thermodynamic expansion reinforces the influx-driven growth and more than compensates for flow acceleration.

It remains to account for the pronounced fall of the sonic line in M6B16. Whereas an inviscid subsonic streamtube would expand under an APG, close to the plate the fluid exchanges both momentum and heat with the flow above it. Here the pressure rises more than fourfold with little change in the adiabatic wall temperature $T_w$. Density therefore increases substantially even very close to the wall. At the same time the wall velocity gradient $(\partial\bar u/\partial y)_w=\tau_w/\mu_w$ triples. With little change in the local speed of sound near the wall, the mean flow reaches sonic speed at less than $40\%$ of the original distance from the plate, as seen in figure~\ref{Fig:scales_evol}(\textit{a}).

\section{Velocity and stress distributions, skin friction and heat transport}\label{sec:statistics}

Across the compression zone of M6B16, the boundary-layer thickness decreases by nearly one third in geometric units while more than doubling in local wall units. In this section, we examine how this contrasting geometric contraction and inner--outer scale separation affect outer velocity-defect self-similarity, inner velocity transformations, Reynolds-stress scaling, skin-friction evolution and turbulent thermal transport.

\subsection{Mean-velocity defect similarity and inner velocity transformations}\label{subsec:self_similar}
The near constancy of $H_K$ in figure~\ref{Fig:scales_evol}(\textit{d}) suggests that the outer mean-velocity profiles may remain approximately self-similar despite the strong compression. In incompressible and moderate-supersonic APG boundary layers, however, no single outer velocity scale is universally optimal across all pressure-gradient regimes \citep{maciel2018,gibis2019}. Classical wall-shear scaling based on the friction velocity $u_\tau$ is well suited to ZPG and mild-APG flows \citep{clauser1954}, whereas stronger APGs have motivated the pressure-gradient velocity scale $U_{po}$ \citep{mellor1966equilibrium,maciel2018} and the mixing-layer scale $U_m$ of \citet{gungor2016}, which reflects the shear-layer-like wake of large-defect profiles. Outer scaling with the edge velocity $U_e$ \citep{castillo2001} and the Zagarola--Smits (ZS) deficit velocity \citep{zagarola1998}, representing the mean velocity deficit across the layer, have likewise been widely employed. Extending this framework to compressible flows, \citet{gibis2019} formulated consistent compressible counterparts of the edge, friction and ZS scales alongside a Rotta--Clauser (RC) variant tailored to recover the kinematic parameter $\beta_K$. To test outer self-similarity under high-Mach-number compressive thinning, we evaluate the streamwise collapse of the Favre velocity defect $(U_e-\tilde u)/U_0$ using all six candidate scales summarized in table~\ref{tab:velocity}, with $\mathrm{d}p_e/\mathrm{d}x=\beta\tau_w/\delta^*$ in $U_{po}$.

\begin{table}
    \centering
    \setlength{\tabcolsep}{9pt}
    \begin{tabular}{lllcc}
        Scale & Subscript & $U_0$ & $D$ (M2B09) & $D$ (M6B16) \\[5pt]
        Edge & $e$ & $U_e$ & $0.96\%$ & $2.24\%$ \\[5pt]
        Friction & $\tau$ & $\left(\dfrac{\rho_w\delta_K^*}{\rho_e\delta^*}\right)^{1/2}u_\tau$ & $0.96\%$ & $3.57\%$ \\[7pt]
        Mixing layer & $m$ & $2\bigl[U_e-\tilde{u}(0.5\delta)\bigr]$ & $0.43\%$ & $1.09\%$ \\[5pt]
        Pressure gradient & $po$ & $\left(\dfrac{\delta^*}{\rho_e}\dfrac{\mathrm{d}p_e}{\mathrm{d}x}\right)^{1/2}$ & $1.68\%$ & $2.68\%$ \\[7pt]
        Rotta--Clauser & $\mathrm{RC}$ & $\left(\dfrac{\delta_K^*}{\delta^*}\dfrac{U_e\tau_w}{\rho_e}\right)^{1/3}$ & $0.96\%$ & $3.11\%$ \\[7pt]
        Zagarola--Smits & $\mathrm{ZS}$ & $U_e\dfrac{\delta_K^*}{\delta}$ & $0.37\%$ & $1.06\%$
    \end{tabular}
    \captionsetup{justification=raggedright}
    \caption{Candidate outer velocity scales $U_0$ and relative streamwise velocity-defect dispersion $D[f]$ defined in~\eqref{eq:outer_dispersion} across $0.2\le y/\delta\le 0.9$ for M2B09 ($\mathit{Re}_\tau=700\text{--}900$) and M6B16 ($\mathit{Re}_\tau=750\text{--}1050$).}
    \label{tab:velocity}
\end{table}

Within each $\beta_K$ plateau we take profiles at intervals of $\Delta\mathit{Re}_\tau=50$, from $700$ to $900$ in M2B09 and from $750$ to $1050$ in M6B16. To exclude the inner region and the intermittent edge, we restrict the comparison to $0.2\leq\eta\leq0.9$. Denoting the scaled defect profile at station $j$ by $f_j$ and the average over stations by $\langle\cdot\rangle_s$, the relative dispersion is defined as
\begin{equation}
    D[f]=\left[
    \frac{\displaystyle\int_{0.2}^{0.9}
    \left\langle\left(f_j-\langle f_j\rangle_s\right)^2\right\rangle_s\,\mathrm{d}\eta}
    {\displaystyle\int_{0.2}^{0.9}\langle f_j\rangle_s^2\,\mathrm{d}\eta}
    \right]^{1/2}.
    \label{eq:outer_dispersion}
\end{equation}

\begin{figure}
    \centering
    \includegraphics[width=\columnwidth]{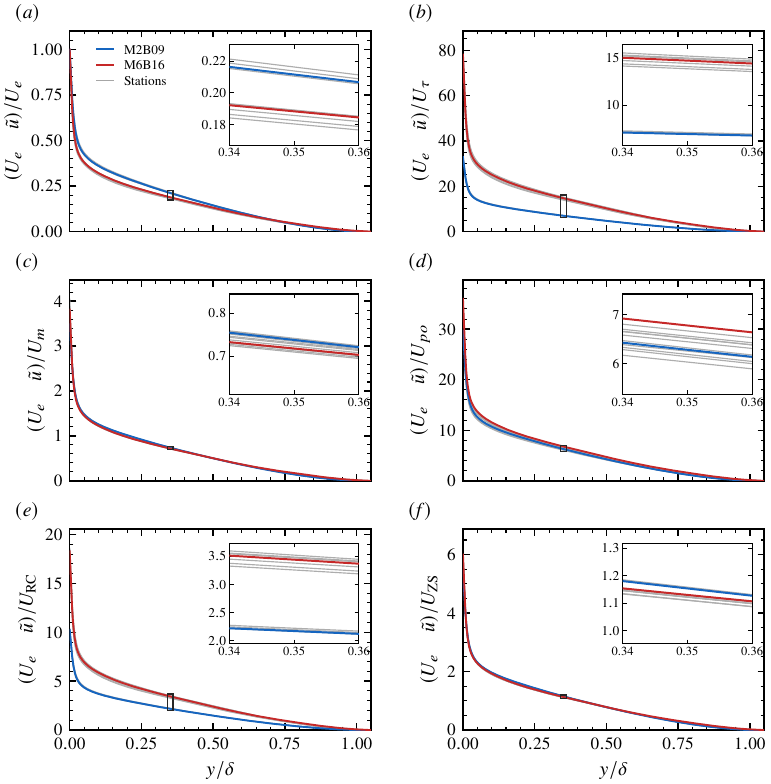}
    \captionsetup{justification=raggedright}
    \caption{Streamwise self-similarity of the outer Favre velocity defect $(U_e-\tilde{u})/U_0$ for M2B09 ($\mathit{Re}_\tau=700\text{--}900$, blue) and M6B16 ($\mathit{Re}_\tau=750\text{--}1050$, red) at intervals of $\Delta\mathit{Re}_\tau=50$ under (\textit{a}) edge, (\textit{b}) friction, (\textit{c}) mixing-layer, (\textit{d}) pressure-gradient, (\textit{e}) Rotta--Clauser and (\textit{f}) Zagarola--Smits scaling. For each case, the central streamwise station is highlighted in colour and the remaining stations are shown in thin grey; insets enlarge the region $0.34\le y/\delta\le 0.36$ marked by the small rectangle. Corresponding dispersion metrics $D[f]$ from~\eqref{eq:outer_dispersion} are listed in table~\ref{tab:velocity}.}
    \label{Fig:self_u}
\end{figure}

Figure~\ref{Fig:self_u} compares the scaled velocity-defect profiles across the quasi-equilibrium intervals of M2B09 and M6B16, with the corresponding dispersion metrics $D$ summarized in table~\ref{tab:velocity}. In M2B09, the edge, friction and RC scales yield virtually identical streamwise collapse, each giving a dispersion of $0.96\%$. In M6B16, by contrast, the friction and RC scalings leave a noticeable downstream drift in figure~\ref{Fig:self_u}(\textit{b},\textit{e}) because both scales contain density or integral-thickness ratios that evolve appreciably along the compression zone. The tightest collapse in both flows is achieved under ZS scaling, with $D=0.37\%$ in M2B09 and $1.06\%$ in M6B16, closely followed by the mixing-layer scaling. Moreover, under both mixing-layer and ZS scaling in figure~\ref{Fig:self_u}(\textit{c},\textit{f}), the profiles of the thickening M2B09 layer and the contracting M6B16 layer nearly coincide across $y/\delta\gtrsim 0.15$, consistent with earlier observations across different pressure gradients and Mach numbers \citep{gungor2016,gibis2019}.

Closer to the wall, the steep wall-normal density and viscosity variations in M6B16 provide a stringent test of compressible mean-velocity transformations. Defining $R=\bar\rho/\rho_w$ and $M=\bar\mu/\mu_w$, we evaluate the density-weighted transformation of \citet{van1951turbulent}, the data-driven rescaling of \citet{volpiani2020}, and the total-stress-based formulation of \citet{griffin2021}, hereafter referred to as the GFM transformation:
\begin{equation}
    U_{\mathrm{VD}}^+=\int_0^{U^+}\sqrt{R}\,\mathrm{d}U^+,
    \label{eq:VD}
\end{equation}
\begin{equation}
    U_{\mathrm{V}}^+=\int_0^{U^+}\sqrt{R/M}\,\mathrm{d}U^+,
    \qquad y_{\mathrm{V}}^+=\int_0^{y^+}R^{1/2}M^{-3/2}\,\mathrm{d}y^+,
    \label{eq:volpiani}
\end{equation}
\begin{equation}
    U_{\mathrm{GFM}}^+=\int_0^{y^*}\frac{S_{\mathrm{eq}}^+}{1+S_{\mathrm{eq}}^+-S_{\mathrm{TL}}^+}\,\mathrm{d}y^*,\qquad
    S_{\mathrm{eq}}^+=\frac{1}{M}\frac{\mathrm{d}U^+}{\mathrm{d}y^*},\qquad
    S_{\mathrm{TL}}^+=M\frac{\mathrm{d}U^+}{\mathrm{d}y^+},
    \label{eq:GFM1}
\end{equation}
where $U=\bar u$, $U^+=U/u_\tau$ and $y^+=(y/\delta)\mathit{Re}_\tau$. In the GFM transformation $y^*=y^+\sqrt{R}/M$ denotes the semi-local coordinate.

\begin{figure}
    \centering
    \includegraphics[width=\columnwidth]{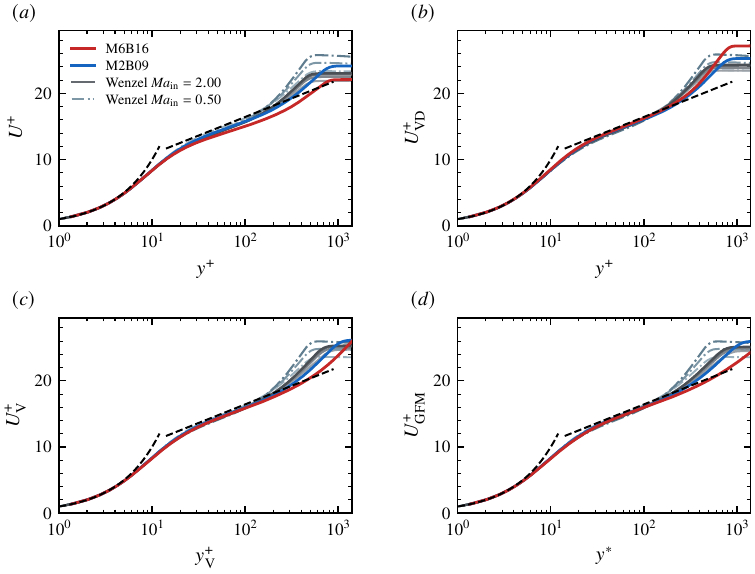}
    \captionsetup{justification=raggedright}
    \caption{Inner mean-velocity profiles across nine compressible APG boundary layers: (\textit{a}) untransformed wall units, (\textit{b}) van Driest, (\textit{c}) Volpiani and (\textit{d}) GFM transformations. Red and blue solid curves denote M6B16 and M2B09 at $\mathit{Re}_\tau=800$; thin grey solid and dash-dotted curves denote the $\mathit{Ma}_{\mathrm{in}}=2.00$ and $0.50$ APG series of \citet{wenzel2019} at $\mathit{Re}_\tau=500$. Dashed black lines show $U^+=\xi$ and $\ln\xi/0.41+5.2$.}
    \label{Fig:transform}
\end{figure}

For this comparison, shown in figure~\ref{Fig:transform}, we use the stations at $\mathit{Re}_\tau=800$ in both M2B09 and M6B16, together with the seven APG profiles of \citet{wenzel2019} at $\mathit{Re}_\tau=500$, comprising three subsonic cases ($\beta_K=0.19,0.58,1.05$) and four supersonic cases ($\beta_K=0.15,0.42,0.55,0.69$). To quantify small departures from the canonical inner law, all profiles are compared against the same ZPG logarithmic reference $U_{\log}^+(\xi)=\ln\xi/0.41+5.2$, with $\xi=y^+,y^+,y_{\mathrm{V}}^+,y^*$ in figures~\ref{Fig:transform}(\textit{a}--\textit{d}), respectively, using the mean absolute relative error (MARE) over the common interval $30\le y^+\le 0.2\mathit{Re}_\tau$,
\begin{equation}
    \mathrm{MARE}_j=\frac{1}{0.2\mathit{Re}_\tau-30}
    \int_{30}^{0.2\mathit{Re}_\tau}
    \left|\frac{U_j^+(y^+)-U_{\log}^+\bigl(\xi_j(y^+)\bigr)}
    {U_{\log}^+\bigl(\xi_j(y^+)\bigr)}\right|\,\mathrm{d}y^+.
    \label{eq:velocity_mare}
\end{equation}

\begin{figure}
    \centering
    \includegraphics[width=\columnwidth]{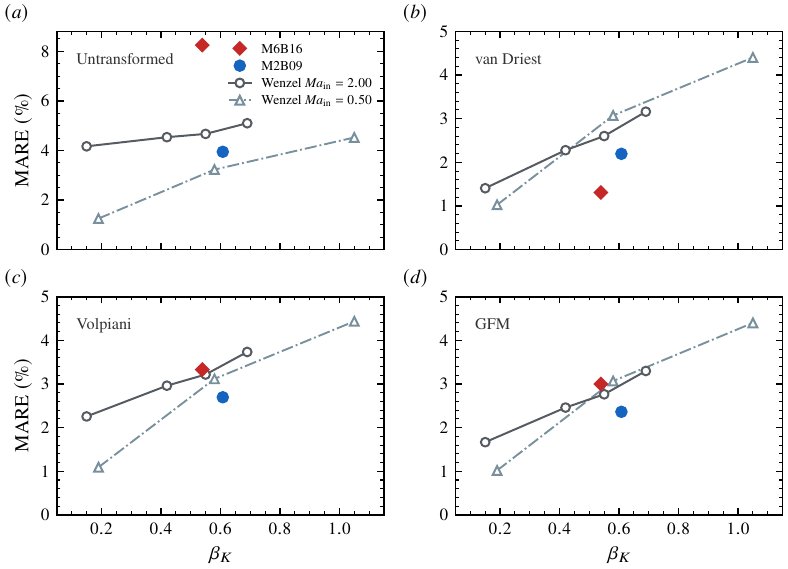}
    \captionsetup{justification=raggedright}
    \caption{Mean absolute relative error~\eqref{eq:velocity_mare} from the ZPG logarithmic law over $30\le y^+\le 0.2\mathit{Re}_\tau$ plotted against $\beta_K$: (\textit{a}) untransformed, (\textit{b}) van Driest, (\textit{c}) Volpiani and (\textit{d}) GFM transformations.}
    \label{Fig:velocity_error}
\end{figure}

In untransformed wall units, the mean velocity of M6B16 lies well below the lower-Mach-number profiles in figure~\ref{Fig:transform}(\textit{a}). Visually, all three transformations in figures~\ref{Fig:transform}(\textit{b}--\textit{d}) collapse the inner profiles closely onto the logarithmic law, reducing the MARE from $8.24\%$ to $1.3\text{--}3.3\%$ in M6B16 and from $3.94\%$ to $2.2\text{--}2.7\%$ in M2B09. Closer inspection of the MARE distributions in figure~\ref{Fig:velocity_error}, however, reveals a systematic pressure-gradient trend: within both the subsonic and supersonic reference series, the departure from the ZPG logarithmic law increases steadily with $\beta_K$ for all three transformations. Under the Volpiani and GFM transformations, the MARE of M6B16 lies in the range $3.0\text{--}3.3\%$, closely aligned with the lower-Mach-number flows at comparable $\beta_K$, whereas the smaller error of $1.31\%$ under the van Driest transformation reflects partial cancellation between the opposing shifts introduced by strong wall heating and the APG. Overall, mean-property transformations remove leading compressibility effects up to $\mathit{Ma}_e=4.34$, while the residual pressure-gradient dependence noted by \citet{bai2022compressible} at lower Mach numbers remains evident.

\subsection{Local hybrid scaling of the Reynolds stresses}\label{subsec:hybrid_stress}
\begin{figure}
    \centering
    \includegraphics[width=\columnwidth]{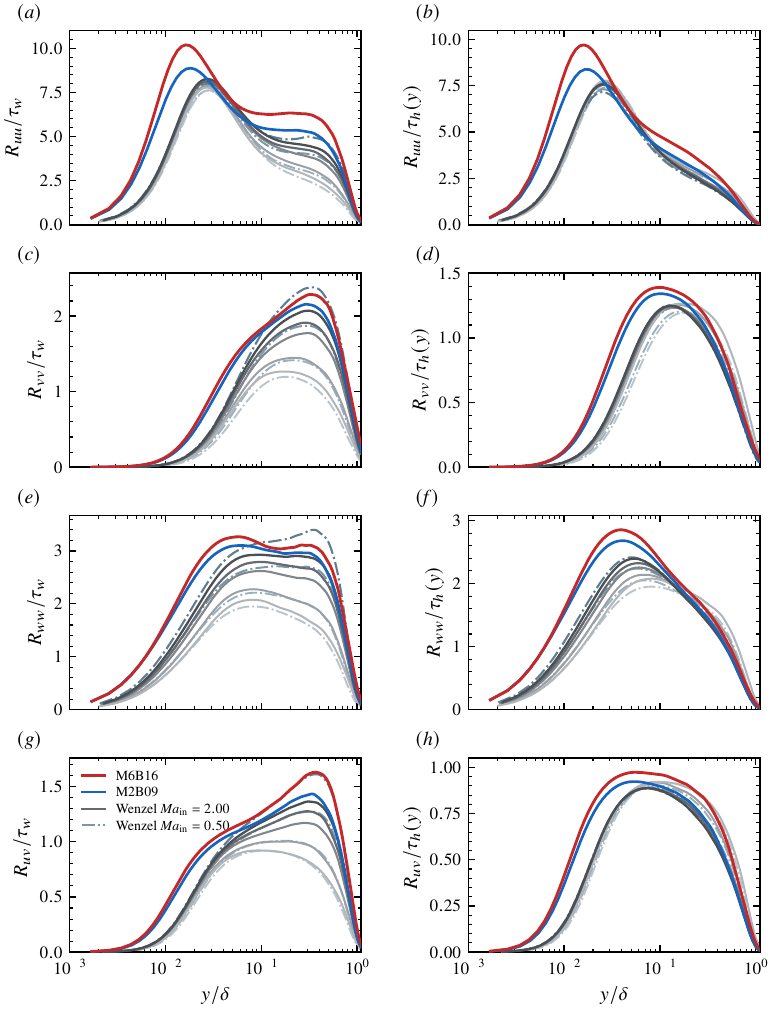}
    \captionsetup{justification=raggedright}
    \caption{Cross-case comparison of Favre Reynolds stresses under wall-stress normalization $R_{ij}/\tau_w$ (left: \textit{a},\textit{c},\textit{e},\textit{g}) and local hybrid normalization $R_{ij}/\tau_h(y)$ (right: \textit{b},\textit{d},\textit{f},\textit{h}) plotted against $y/\delta$ across 11 compressible APG and ZPG boundary layers: M6B16 (red) and M2B09 (blue) at $\mathit{Re}_\tau=800$, and nine subsonic ($\mathit{Ma}_{\mathrm{in}}=0.50$, dash-dotted grey) and supersonic ($\mathit{Ma}_{\mathrm{in}}=2.00$, solid grey) ZPG/APG cases of \citet{wenzel2019} at $\mathit{Re}_\tau=500$.}
    \label{Fig:database_hybrid_scaling}
\end{figure}

Although M6B16 undergoes sustained geometric contraction, its outer turbulence does not weaken as in an accelerating incompressible boundary layer. Instead, figure~\ref{Fig:database_hybrid_scaling}(\textit{a}) reveals a broad outer plateau of elevated streamwise Reynolds stress when the Favre stresses $R_{ij}=\bar\rho\widetilde{u_i''u_j''}$ are normalized by $\tau_w$. This outer amplification reflects the integrated adverse pressure force between the wall and height $y$. In incompressible APG boundary layers, \citet{romero2022scaling} accounted for this contribution by adding $y(\mathrm{d}p_e/\mathrm{d}x)/\rho$ to $u_\tau^2$, while \citet{gomez2025} extended the formulation using an upstream-averaged $\beta$ for flows with strong history effects. This incompressible scaling framework can be readily extended to the present compressible quasi-equilibrium cases by defining a local hybrid stress scale $\tau_h(y)$ and the corresponding semi-local hybrid velocity scale $u_h^\star(y)$ as
\begin{equation}
    \tau_h(y)=\tau_w\left(1+\beta\frac{y}{\delta^*}\right)
             =\tau_w\left(1+\beta_K\frac{y}{\delta_K^*}\right),\qquad
    u_h^{\star 2}(y)=\frac{\tau_h(y)}{\bar{\rho}(y)},\qquad
    \frac{R_{ij}}{\tau_h(y)}=\frac{\widetilde{u_i''u_j''}}{u_h^{\star 2}(y)},
\label{eq:hybrid_scale}
\end{equation}
where $\beta/\delta^*=\beta_K/\delta_K^*$ renders the compressible and kinematic definitions algebraically identical, and $\tau_h(y)$ reduces smoothly to $\tau_w$ both as $y\to 0$ and in ZPG flows.

Figure~\ref{Fig:database_hybrid_scaling} compares $R_{ij}/\tau_w$ with $R_{ij}/\tau_h(y)$ across 11 subsonic and supersonic boundary layers, comprising the two present APG simulations (M2B09 and M6B16) together with nine ZPG and APG reference cases of \citet{wenzel2019}. The improvement is most pronounced for the Reynolds shear stress in figures~\ref{Fig:database_hybrid_scaling}(\textit{g}) and~\ref{Fig:database_hybrid_scaling}(\textit{h}): under hybrid scaling, all 11 maxima of $-R_{uv}/\tau_h$ collapse within $0.89\text{--}0.97$ across $\beta_K\in[0,1.05]$ and $\mathit{Ma}_e\in[0.38,4.34]$. The outer spread in the normal stresses is likewise reduced substantially, and the prominent outer plateau of $R_{uu}/\tau_w$ in M6B16 is converted into a monotonically decaying outer branch in figure~\ref{Fig:database_hybrid_scaling}(\textit{b}). Near the wall, $\tau_h(y)$ approaches $\tau_w$ and the two normalizations yield essentially identical distributions. The apparent inward shift of the near-wall peaks of M2B09 and M6B16 relative to the $\mathit{Re}_\tau=500$ reference ensemble is simply an outer-coordinate scale-separation effect that disappears when plotted in wall or semi-local units. The higher inner peak amplitudes of $R_{uu}$ and $R_{ww}$ in M2B09 and M6B16 are consistent with the established Reynolds-number growth of wall-parallel velocity variances \citep{sillero2013,cogo2022}, while the modest remaining outer elevation of $R_{uu}/\tau_h$ in M6B16 reflects its substantially larger semi-local scale separation, with $\mathit{Re}_\tau^*\approx 4800$ compared with $\approx 1100$ in M2B09.

\subsection{Streamwise increase in skin friction under compression}\label{subsec:cf_transform}
Across the quasi-equilibrium APG interval of M6B16, the skin-friction coefficient $c_f$ increases by $13.1\%$, from $0.944\times10^{-3}$ to $1.068\times10^{-3}$, even as $\mathit{Re}_\theta$ nearly doubles from $8089$ to $15049$; by contrast, $c_f$ decreases by $3.8\%$ over the APG interval of M2B09. Despite this streamwise rise in $c_f$, the dimensionless friction velocity $u_\tau/U_e$ decreases downstream in both simulations. This apparent contrast arises because $u_\tau$ is defined with the wall density $\rho_w$ whereas $c_f$ is normalized by the edge density $\rho_e$, yielding the exact decomposition
\begin{equation}
    c_f \equiv 2\left(\frac{\rho_w}{\rho_e}\right)\left(\frac{u_\tau}{U_e}\right)^2
    \quad\Longrightarrow\quad
    \Delta\ln c_f = \Delta\ln\!\left(\frac{\rho_w}{\rho_e}\right)
                  + \Delta\ln\!\left[\left(\frac{u_\tau}{U_e}\right)^2\right],
    \label{eq:cf_identity}
\end{equation}
where $\Delta$ denotes the downstream value minus the upstream value. In M6B16, the kinematic velocity term contributes $-0.241$, comparable to the $\mathit{Ma}_{\mathrm{in}}=2.00$ APG cases of \citet{wenzel2019}. However, because streamwise compression raises the edge temperature while the adiabatic wall temperature changes little, the density ratio $\rho_w/\rho_e$ increases from $0.185$ to $0.266$. The resulting thermodynamic increment of $0.364$ outweighs the kinematic decay and produces the net rise $\Delta\ln c_f=0.123$.

\begin{figure}
    \centering
    \includegraphics[width=\columnwidth]{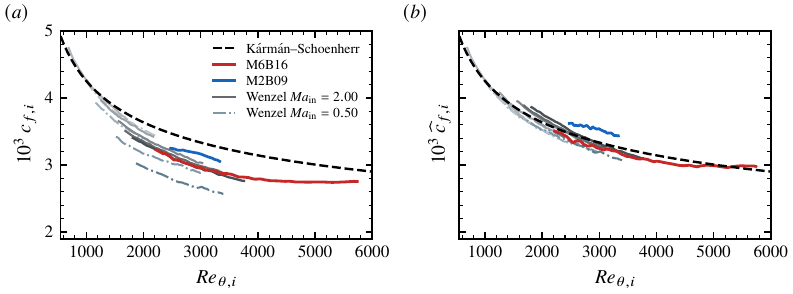}
    \captionsetup{justification=raggedright}
    \caption{Compressibility--APG mapping of skin friction across 11 subsonic and supersonic ZPG and APG boundary layers: (\textit{a}) van Driest II transformed $10^3\,c_{f,i}$ versus $\mathit{Re}_{\theta,i}$ and (\textit{b}) local-$\beta_K$-corrected $10^3\,\widehat{c}_{f,i}$ from~\eqref{eq:cf_correction} compared against the K\'arm\'an--Schoenherr ZPG relation~\eqref{eq:KS} (dashed black).}
    \label{Fig:cf_master}
\end{figure}

Since this anomalous rise in $c_f$ stems from mean density evolution, a compressibility transformation should restore the usual downward Reynolds-number trend. Applying the adiabatic van Driest II transformation \citep{van1956},
\begin{equation}
    c_{f,i}=F_c c_f,\qquad
    F_c=\left[\int_0^1\sqrt{\frac{\bar{\rho}}{\rho_e}}\,
    \mathrm{d}\left(\frac{U}{U_e}\right)\right]^{-2},\qquad
    \mathit{Re}_{\theta,i}=\mathit{Re}_{\theta}\frac{\mu_e}{\mu_w},
    \label{eq:VDII}
\end{equation}
absorbs the streamwise decrease of $F_c$ in M6B16 and recovers an overall decreasing $c_{f,i}(\mathit{Re}_{\theta,i})$ trajectory alongside the other APG flows in figure~\ref{Fig:cf_master}(\textit{a}). Relative to the incompressible ZPG K\'arm\'an--Schoenherr relation \citep{schoenherr1932resistance},
\begin{equation}
    c_{f,0}=\left[17.08\bigl(\log_{10}\mathit{Re}_{\theta,i}\bigr)^2
    +25.11\log_{10}\mathit{Re}_{\theta,i}+6.012\right]^{-1},
    \label{eq:KS}
\end{equation}
the transformed APG curves remain systematically shifted downward with increasing $\beta_K$, indicating that mean-property transformation alone removes compressibility effects without accounting for pressure-gradient-induced wake growth. To unify both effects across Mach numbers, we couple the van Driest II mapping with the incompressible constant-$\beta$ skin-friction relation of \citet{vinuesa2017}, replacing the incompressible Clauser parameter with the local kinematic parameter $\beta_K$ so that density stratification is absorbed exclusively by $F_c$:
\begin{equation}
    \widehat{c}_{f,i}=c_{f,i}H_0^{\beta_K/2},
    \qquad H_0=\left(1-7.135\sqrt{c_{f,0}/2}\right)^{-1},
    \label{eq:cf_correction}
\end{equation}
where $H_0$ is the ZPG incompressible shape factor associated with $c_{f,0}(\mathit{Re}_{\theta,i})$. As shown in figure~\ref{Fig:cf_master}(\textit{b}), this two-step mapping collapses all 11 subsonic, moderate-supersonic and high-Mach-number ZPG and APG trajectories closely onto the K\'arm\'an--Schoenherr curve, reducing the median relative departure of M6B16 from $10.6\%$ after van Driest II alone to $2.2\%$. Compressibility and quasi-equilibrium APG effects on adiabatic skin friction thus factorize cleanly even under strong high-Mach-number compression, providing a compact skin-friction scaling relation $c_f\simeq F_c^{-1}H_0^{-\beta_K/2}c_{f,0}(\mathit{Re}_{\theta,i})$ without introducing additional empirical parameters. We also note that replacing van Driest II with the generalized skin-friction transformation of \citet{zhao2025vandriest}, which improves accuracy under strong wall heat transfer, yields virtually identical results owing to the adiabatic wall condition applied in the present cases and is therefore omitted for brevity.

\begin{figure}
    \centering
    \includegraphics[width=0.76\columnwidth]{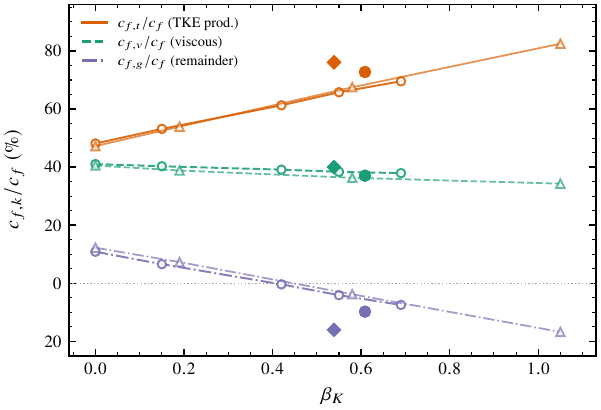}
    \captionsetup{justification=raggedright}
    \caption{Fractional contributions to skin friction from~\eqref{eq:RD_decomp} versus $\beta_K$ at representative stations. Open circles and triangles denote the $\mathit{Ma}_{\mathrm{in}}=2.00$ and $\mathit{Ma}_{\mathrm{in}}=0.50$ cases of \citet{wenzel2019}, respectively. The filled circles and filled diamonds denote M2B09 and M6B16 at $\mathit{Re}_\tau=800$, respectively.}
    \label{Fig:RD_shares}
\end{figure}

While~\eqref{eq:cf_identity} clarifies why $c_f$ and $u_\tau/U_e$ evolve in opposite directions, it does not identify how wall-drag generation is distributed across the boundary layer. To quantify the dynamical contributions to $c_f$, we employ the compressible extension of the Renard--Deck decomposition \citep{renard2016,li2019,fan2019},
\begin{equation}
    c_f = \underbrace{\frac{2}{\rho_e U_e^3}\int_0^{1.5\delta}\bar{\mu}\left(\frac{\partial\tilde{u}}{\partial y}\right)^2\mathrm{d}y}_{c_{f,v}}
        + \underbrace{\frac{2}{\rho_e U_e^3}\int_0^{1.5\delta}\left(-\bar{\rho}\widetilde{u''v''}\right)\frac{\partial\tilde{u}}{\partial y}\,\mathrm{d}y}_{c_{f,t}}
        + c_{f,g},
    \label{eq:RD_decomp}
\end{equation}
where $c_{f,v}=\int_0^{1.5\delta}\mathcal{I}_v\,\mathrm{d}y$ and $c_{f,t}=\int_0^{1.5\delta}\mathcal{I}_t\,\mathrm{d}y$ represent wall friction generated by direct viscous dissipation of mean kinetic energy and by turbulent kinetic energy (TKE) production, respectively, with integrands $\mathcal{I}_v=2\bar{\mu}(\partial\tilde{u}/\partial y)^2/(\rho_e U_e^3)$ and $\mathcal{I}_t=2(-\bar{\rho}\widetilde{u''v''})(\partial\tilde{u}/\partial y)/(\rho_e U_e^3)$, while $c_{f,g}=c_f-c_{f,v}-c_{f,t}$ collects spatial growth and mean-flow work against the pressure gradient. Figure~\ref{Fig:RD_shares} shows the fractional shares $c_{f,k}/c_f$ as functions of $\beta_K$ at representative fully developed stations across the 11 ZPG and APG datasets. In the two ZPG reference flows, TKE production accounts for $47\text{--}48\%$ of $c_f$, whereas its share rises systematically with $\beta_K$ to reach $72.7\%$ in M2B09 and $76.1\%$ in M6B16 as $c_{f,g}/c_f$ turns negative under APG loading.

\begin{figure}
    \centering
    \includegraphics[width=\columnwidth]{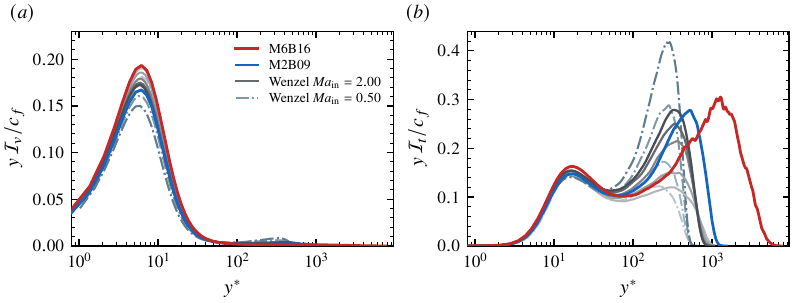}
    \captionsetup{justification=raggedright}
    \caption{Premultiplied wall-normal integrands of the compressible Renard--Deck decomposition~\eqref{eq:RD_decomp} versus semi-local coordinate $y^*$ across the 11 ZPG and APG cases: (\textit{a}) direct viscous dissipation $y\,\mathcal{I}_v/c_f$ and (\textit{b}) TKE production $y\,\mathcal{I}_t/c_f$.}
    \label{Fig:RD_integrands}
\end{figure}

To examine the wall-normal distribution of these drag-generating mechanisms, figure~\ref{Fig:RD_integrands} presents the premultiplied integrands $y\,\mathcal{I}_v/c_f$ and $y\,\mathcal{I}_t/c_f$ against $y^*$ across the 11 ZPG and APG cases. Direct viscous dissipation in figure~\ref{Fig:RD_integrands}(\textit{a}) collapses onto a universal near-wall peak at $y^*\simeq 6\text{--}7$ and becomes negligible beyond $y^*\approx 50$. By contrast, TKE production in figure~\ref{Fig:RD_integrands}(\textit{b}) exhibits an invariant buffer-layer peak near $y^*\simeq 16$ together with a pronounced outer-layer peak that amplifies rapidly with $\beta_K$ across all APG cases and extends further outward with semi-local Reynolds number in M2B09 and M6B16, making turbulent production, driven increasingly by its outer-layer peak, the primary dynamical contributor to skin friction under strong APG loading.

\subsection{Thermal transport and mean velocity--temperature relations}\label{subsec:thermal}
\begin{figure}
    \centering
    \includegraphics[width=\columnwidth]{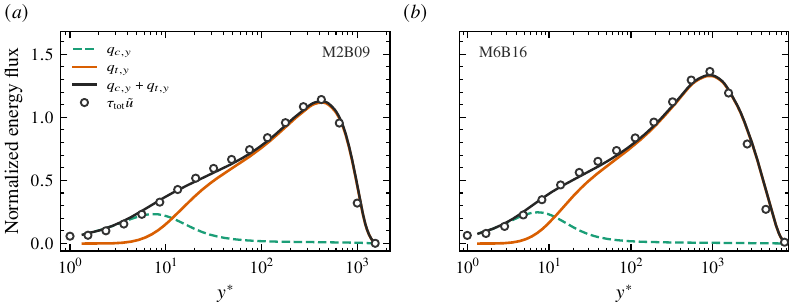}
    \captionsetup{justification=raggedright}
    \caption{Internal thermal--mechanical energy-flux balance~\eqref{eq:energy_flux_balance} normalized by $\tau_w U_e$ versus semi-local coordinate $y^*$ for (\textit{a}) M2B09 and (\textit{b}) M6B16 at $\mathit{Re}_\tau=800$: molecular conductive flux $q_{c,y}$ (green dashed), wall-normal turbulent heat flux $q_{t,y}=\bar{\rho}c_p\widetilde{v''T''}$ (orange solid), total outward heat flux $q_{c,y}+q_{t,y}$ (black solid) and mechanical shear-work flux $\tau_{\mathrm{tot}}\tilde{u}$ (open circles).}
    \label{Fig:energy_flux}
\end{figure}

The Reynolds shear stress appearing in the TKE-production term of~\eqref{eq:RD_decomp} also governs internal mechanical energy transfer: multiplying the total shear stress by the mean velocity gives the downward rate of mechanical shear work across wall-parallel planes. In an adiabatic boundary layer, although the surface heat flux vanishes, integrating the mean total-enthalpy equation shows that this inward mechanical work is balanced to leading order by an outward thermal energy flux \citep{zhang2013},
\begin{equation}
    \underbrace{-\bar{\kappa}\frac{\partial\bar{T}}{\partial y}}_{q_{c,y}}
    + \underbrace{\bar{\rho}c_p\widetilde{v''T''}}_{q_{t,y}}
    \simeq \underbrace{\left(\bar{\mu}\frac{\partial\tilde{u}}{\partial y}-\bar{\rho}\widetilde{u''v''}\right)}_{\tau_{\mathrm{tot}}(y)}\tilde{u}(y).
    \label{eq:energy_flux_balance}
\end{equation}
Figure~\ref{Fig:energy_flux} evaluates each term in~\eqref{eq:energy_flux_balance} normalized by $\tau_w U_e$ against $y^*$ for M2B09 and M6B16. Very close to the wall, outward thermal transport is dominated by molecular conduction $q_{c,y}$, which peaks at $y^*\simeq 7\text{--}8$ before giving way to the turbulent heat flux $q_{t,y}$ around $y^*\simeq 12$. Across the logarithmic and outer layers, $q_{t,y}$ carries virtually all of the outward heat transport, reaching $1.33\,\tau_w U_e$ in M6B16, yet the total outward heat flux $q_{c,y}+q_{t,y}$ continues to track the mechanical shear work $\tau_{\mathrm{tot}}\tilde{u}$ closely throughout the boundary layer.

\begin{figure}
    \centering
    \includegraphics[width=\columnwidth]{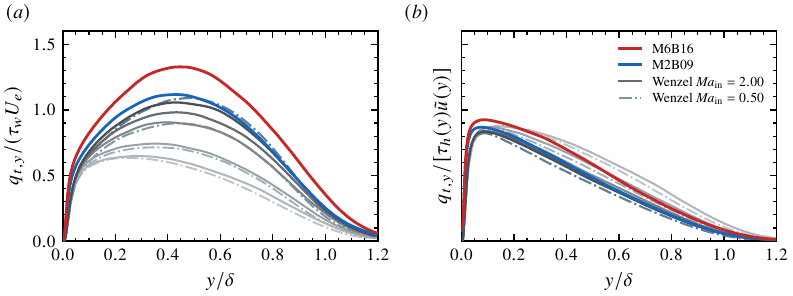}
    \captionsetup{justification=raggedright}
    \caption{Cross-case comparison of the wall-normal turbulent heat flux $q_{t,y}=\bar{\rho}c_p\widetilde{v''T''}$ across all 11 subsonic and supersonic ZPG and APG boundary layers on a shared vertical scale: (\textit{a}) conventional wall shear-work normalization $q_{t,y}/(\tau_w U_e)$ and (\textit{b}) local hybrid shear-work normalization $q_{t,y}/[\tau_h(y)\tilde{u}(y)]$. Line styles and colours match figure~\ref{Fig:database_hybrid_scaling}.}
    \label{Fig:heat_flux_scaling}
\end{figure}

This close local balance directly links outer turbulent heat transport to the hybrid stress scale~\eqref{eq:hybrid_scale}. Where molecular transport is negligible, equation~\eqref{eq:energy_flux_balance} simplifies to $q_{t,y}\simeq -R_{uv}\tilde u$, giving
\begin{equation}
    \frac{q_{t,y}}{\tau_h\tilde u}\simeq -\frac{R_{uv}}{\tau_h}.
    \label{eq:heat_hybrid}
\end{equation}
Figure~\ref{Fig:heat_flux_scaling} tests this relation across all 11 ZPG and APG boundary layers. Under conventional wall normalization $q_{t,y}/(\tau_w U_e)$ in figure~\ref{Fig:heat_flux_scaling}(\textit{a}), the outer maxima span more than a factor of two, rising from $0.63\text{--}0.65$ in the ZPG cases to $1.12$ in M2B09 and $1.33$ in M6B16. When normalized instead by the local hybrid shear-work scale $\tau_h(y)\tilde u(y)$ in figure~\ref{Fig:heat_flux_scaling}(\textit{b}), all 11 peak values cluster tightly within $0.82\text{--}0.93$, mirroring the shear-stress collapse in figure~\ref{Fig:database_hybrid_scaling}(\textit{h}), suggesting that outer turbulent heat transport and momentum transfer remain governed by the same pressure-gradient-augmented shear scale even under strong high-Mach-number compression.

\begin{figure}
    \centering
    \includegraphics[width=\columnwidth]{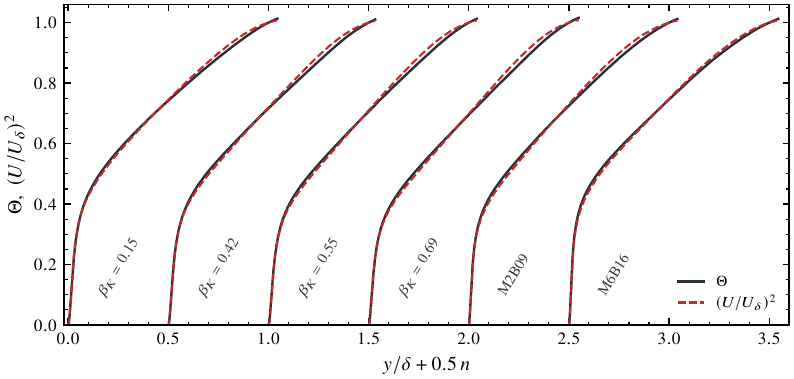}
    \captionsetup{justification=raggedright}
    \caption{Normalized mean-temperature profiles $\Theta=(T_w-\bar{T})/(T_w-T_\delta)$ (solid) compared with $(U/U_\delta)^2$ (dashed) against $y/\delta+0.5n$ ($n=0,\ldots,5$) for the four supersonic APG cases of \citet{wenzel2019} ($\beta_K=0.15,0.42,0.55,0.69$ at $\mathit{Re}_\tau=500$) and for M2B09 and M6B16 at $\mathit{Re}_\tau=800$.}
    \label{Fig:GRA}
\end{figure}

\begin{figure}
    \centering
    \includegraphics[width=\columnwidth]{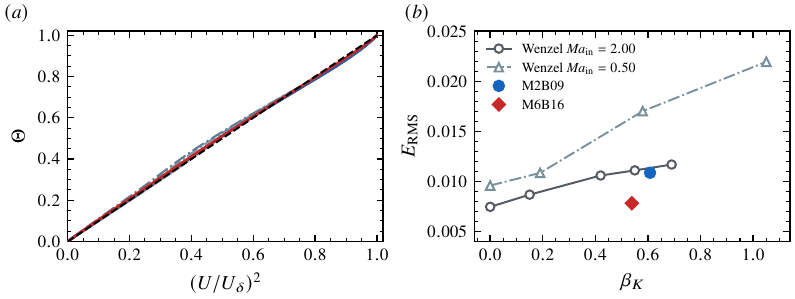}
    \captionsetup{justification=raggedright}
    \caption{Diagnostic of the quadratic mean velocity--temperature relation~\eqref{eq:GRA} across 11 APG and ZPG boundary layers: (\textit{a}) $\Theta$ versus $(U/U_\delta)^2$ (dashed black line denotes equality) and (\textit{b}) integrated departure $E_{\mathrm{RMS}}$ from~\eqref{eq:GRA_error} versus $\beta_K$.}
    \label{Fig:GRA_diag}
\end{figure}

For the mean temperature field, it is helpful to separate the normalized profile shape from the overall wall-to-edge temperature difference. Under adiabatic conditions, both the Walz relation and the generalized Reynolds analogy \citep{walz1969,zhang2013} yield the normalized quadratic velocity--temperature relation
\begin{equation}
    \Theta=\frac{T_w-\bar{T}}{T_w-T_\delta}
    \simeq \left(\frac{U}{U_\delta}\right)^2,
    \qquad U_\delta=U(\delta),\quad T_\delta=\bar{T}(\delta),
    \label{eq:GRA}
\end{equation}
where $T_w$ is the DNS adiabatic wall temperature. Figure~\ref{Fig:GRA} compares $\Theta$ and $(U/U_\delta)^2$ across the six supersonic APG boundary layers, where the two profiles remain nearly indistinguishable throughout the layer. To quantify smaller deviations across all 11 subsonic and supersonic ZPG and APG cases in figure~\ref{Fig:GRA_diag}, we evaluate the root-mean-square departure over $0\le\eta\le 1$,
\begin{equation}
    E_{\mathrm{RMS}}=\left\{\int_0^1
    \left[\Theta-\left(U/U_\delta\right)^2\right]^2
    \,\mathrm{d}\eta\right\}^{1/2}.
    \label{eq:GRA_error}
\end{equation}

\begin{figure}
    \centering
    \includegraphics[width=\columnwidth]{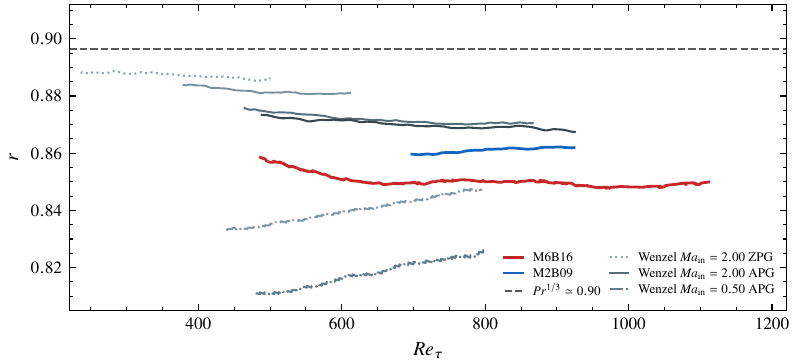}
    \captionsetup{justification=raggedright}
    \caption{Adiabatic recovery factor $r$ defined in~\eqref{eq:recovery} versus $\mathit{Re}_\tau$ for M2B09 (blue), M6B16 (red) and selected reference cases of \citet{wenzel2019} ($\mathit{cZPG}$, $\mathit{cAPG}_{\beta_K=0.15,0.55,0.69}$ at $\mathit{Ma}_{\mathrm{in}}=2.00$, and $\mathit{iAPG}_{\beta_K=0.58,1.05}$ at $\mathit{Ma}_{\mathrm{in}}=0.50$, darkening with increasing $\beta_K$), compared against the classical ZPG estimate $\mathit{Pr}^{1/3}\simeq 0.90$ (dashed).}
    \label{Fig:recovery}
\end{figure}

Although $E_{\mathrm{RMS}}$ increases mildly with $\beta_K$ across both the subsonic and supersonic reference series of \citet{wenzel2019} in figure~\ref{Fig:GRA_diag}(\textit{b}), the quadratic velocity--temperature relation remains accurate across all 11 ZPG and APG cases, as seen directly in figures~\ref{Fig:GRA} and~\ref{Fig:GRA_diag}(\textit{a}). Moreover, at comparable $\beta_K$, the departure tends to decrease with increasing Mach number, with M6B16 exhibiting a smaller error than both M2B09 and the lower-Mach-number reference cases. Reconstructing dimensional temperature profiles from~\eqref{eq:GRA}, however, still requires the adiabatic recovery factor,
\begin{equation}
    r=\frac{2c_p(T_w-T_e)}{U_e^2}.
    \label{eq:recovery}
\end{equation}
As shown in figure~\ref{Fig:recovery}, case $\mathit{cZPG}$ of \citet{wenzel2019} stays close to the classical estimate $\mathit{Pr}^{1/3}\simeq 0.90$, whereas increasing $\beta_K$ systematically depresses $r$ across the APG datasets. In the present simulations, $r$ settles near $0.86$ in M2B09 and decreases gently to $0.85$ towards the downstream end of M6B16. Consistent with the lower-Mach-number observations of \citet{wenzel2019}, strong APG compression lowers the effective wall recovery temperature even while preserving the normalized quadratic velocity--temperature shape, meaning that using the ZPG estimate $\mathit{Pr}^{1/3}$ would systematically overpredict $T_w$.

\section{Summary and conclusions}\label{sec:conclusions}

Direct numerical simulations of quasi-equilibrium adiabatic flat-plate turbulent boundary layers under adverse pressure gradients have been performed at inlet Mach numbers of $1.58$ (M2B09) and $5.86$ (M6B16) at comparable kinematic pressure-gradient strengths. To realize a shock-free, sustained APG at high Mach number without wall curvature, a supersonic method-of-characteristics reverse-design procedure was developed from the effective displacement surface and coupled with CEBL turbulent inflow and upper-boundary characteristic relaxation. Whereas M2B09 reproduces the conventional boundary-layer thickening observed at moderate supersonic speeds \citep{wenzel2019}, wallward mean motion in M6B16 extends across most of the layer, causing both the boundary-layer edge and the mean sonic line to move progressively towards the plate even as the friction and momentum-thickness Reynolds numbers increase.
Streamline tracing and an exact mass-balance decomposition show that this geometric contraction is driven by bulk thermodynamic compression rather than detrainment or relaminarization. In M6B16, the Favre-averaged streamlines descend more steeply than the contracting boundary-layer edge, so external fluid continues to enter the layer across $y=\delta$ and the mass flow rate more than doubles. At high Mach number, however, nearly isentropic external compression amplifies a modest drop in outer flow speed into a severalfold rise in edge density; the resulting density-compression term outweighs the influx-driven growth term and, assisted by a fuller mass-flux profile, reduces the boundary-layer thickness by nearly one third. Close to the adiabatic wall, strong pressure recovery at nearly constant wall temperature and sound speed combines with a marked rise in wall shear stress to pull the sonic line sharply towards the plate.

Despite these opposing geometric trends, the underlying kinematic structure of the mean velocity profile remains remarkably robust. Once density weighting is removed, the kinematic shape factor of M6B16 stays nearly constant and closely matches that of M2B09. The outer velocity defect retains tight streamwise self-similarity under both Zagarola--Smits and mixing-layer scaling, under which the profiles of the thickening and contracting layers nearly coincide. Near the wall, the van Driest, Volpiani and GFM transformations remove leading Mach-number effects up to $\mathit{Ma}_e=4.34$, while retaining a weak systematic departure from the ZPG logarithmic law that increases with $\beta_K$.
Thermodynamic compression leaves a distinct signature on wall friction, while turbulent momentum and heat transport follow a unified outer scaling. In M6B16, the friction velocity ratio $u_\tau/U_e$ decreases downstream as in lower-Mach-number flows, but the concurrent rise in the wall-to-edge density ratio $\rho_w/\rho_e$ reverses the net trend into a $13.1\%$ increase in $c_f$. Coupling the van Driest II mapping with Vinuesa's incompressible APG correction evaluated with the local kinematic parameter $\beta_K$ collapses M6B16 alongside M2B09 and the reference ensemble onto the K\'arm\'an--Schoenherr relation, showing that compressibility and quasi-equilibrium APG effects on adiabatic skin friction factorize cleanly. A compressible Renard--Deck decomposition confirms that APG loading shifts wall-drag generation towards an amplified outer-layer TKE-production peak alongside a universal near-wall viscous peak. Across the outer layer, incorporating the local wall-normal pressure-gradient stress into the hybrid stress scale $\tau_h(y)$ collapses the Reynolds shear-stress maxima and substantially reduces outer normal-stress scatter across all 11 ZPG and APG cases. Because outward turbulent heat transport closely balances downward mechanical shear work in the adiabatic interior, normalizing the outer turbulent heat flux by the corresponding local hybrid shear-work scale $\tau_h(y)\tilde{u}(y)$ achieves a comparable collapse. Finally, strong APG compression preserves the normalized quadratic mean velocity--temperature relation while depressing the adiabatic recovery factor below $\mathit{Pr}^{1/3}$, underscoring the need to account for pressure-gradient recovery-factor reduction in high-speed thermal wall models.

\backsection[Acknowledgements]{We thank Dr Christoph Wenzel for providing his simulation data for adverse-pressure-gradient compressible turbulent boundary layers.}

\appendix
\section{Displacement-thickness estimate for the reverse design}\label{app:A}
Tracing characteristics from the effective displacement surface in M6B16 requires an a priori estimate of $\delta^*(x)$ before the DNS is run. For this design stage only, incompressible empirical relations are combined with reference-temperature corrections using $\delta^*=H\theta$; all thicknesses and pressure-gradient parameters reported in \S\S~\ref{sec:method}--\ref{sec:statistics} are extracted directly from the completed DNS fields. Under the isentropic external-flow approximation, the compressible momentum-integral equation reads
\begin{equation}
    \frac{\mathrm{d}\theta}{\mathrm{d}x}
    =\frac{c_f}{2}-(2+H-\mathit{Ma}_e^2)\theta
    \frac{1}{U_e}\frac{\mathrm{d}U_e}{\mathrm{d}x}.
    \label{eq:karman}
\end{equation}
At each marching step, with $\mathcal{R}_\theta=\max(100,\rho_eU_e\theta/\mu_e)$, an auxiliary equilibrium shape factor $H_{\mathrm{eq}}$ is obtained by solving the Ludwieg--Tillmann relation \citep{ludwieg1950}
\begin{equation}
    c_{f,\mathrm{eq}}=0.246\mathcal{R}_\theta^{-0.268}
    10^{-0.678H_{\mathrm{eq}}}
    \label{eq:lt}
\end{equation}
jointly with the Clauser equilibrium locus \citep{clauser1954,nash1966},
\begin{equation}
    \frac{H_{\mathrm{eq}}-1}
    {H_{\mathrm{eq}}\sqrt{c_{f,\mathrm{eq}}/2}}
    =6.1\sqrt{\beta_d+1.81}-1.7,
    \label{eq:clauser}
\end{equation}
followed by non-equilibrium transition adjustments
\begin{equation}
\begin{aligned}
    H_I&=\min\left(3.5,H_{\mathrm{eq}}+12\theta\frac{\mathrm{d}\beta_d}{\mathrm{d}x}\right),\\
    c_{f,I}&=0.246\mathcal{R}_\theta^{-0.268}10^{-0.678H_I}
    \left(1+0.25\frac{\beta_d}{\beta_{d,\max}}\right).
\end{aligned}
\end{equation}
For the auxiliary design march only, $r_d=0.89$ sets $T_w/T_e=1+r_d(\gamma-1)\mathit{Ma}_e^2/2$, and the reference temperature of \citet{eckert1955},
\begin{equation}
    T^*=T_e+0.5(T_w-T_e)+0.22(T_r-T_e),\qquad T_r=T_w,
\end{equation}
gives the compressible shape-factor and skin-friction estimates
\begin{equation}
    H=H_I\frac{T^*}{T_e}+\left(\frac{T_w}{T_e}-1\right),
    \qquad c_f=1.6c_{f,I}\frac{T_{\mathrm{in}}}{T^*},
\end{equation}
where $T_{\mathrm{in}}$ is the fixed inlet static temperature. For $\beta_d\ge 0.01$, the derivatives are
\begin{equation}
\begin{aligned}
    \frac{\mathrm{d}p_e}{\mathrm{d}x}
    &=\frac{\beta_d\rho_eU_e^2c_f}{2H\theta},\\
    \frac{\mathrm{d}U_e}{\mathrm{d}x}
    &=-\frac{1}{\rho_eU_e}\frac{\mathrm{d}p_e}{\mathrm{d}x},\\
    \frac{\mathrm{d}\mathit{Ma}_e}{\mathrm{d}x}
    &=\mathit{Ma}_e\left(1+\frac{\gamma-1}{2}\mathit{Ma}_e^2\right)
    \frac{1}{U_e}\frac{\mathrm{d}U_e}{\mathrm{d}x},
\end{aligned}
\end{equation}
and vanish for $\beta_d<0.01$, with thermodynamic properties determined from fixed inlet total temperature and pressure. Marching explicitly from $\theta(0)=0.01\delta_{\mathrm{in}}$ with step $\Delta x=0.045\delta_{\mathrm{in}}$ yields the effective displacement surface $\delta^*(x)=H\theta$ supplied to~\eqref{eq:moc_characteristics}.

\section{Integral thicknesses and sensitivity to the upper integration limit}\label{app:integral_thickness}

\begin{figure}
    \centering
    \includegraphics[width=\columnwidth]{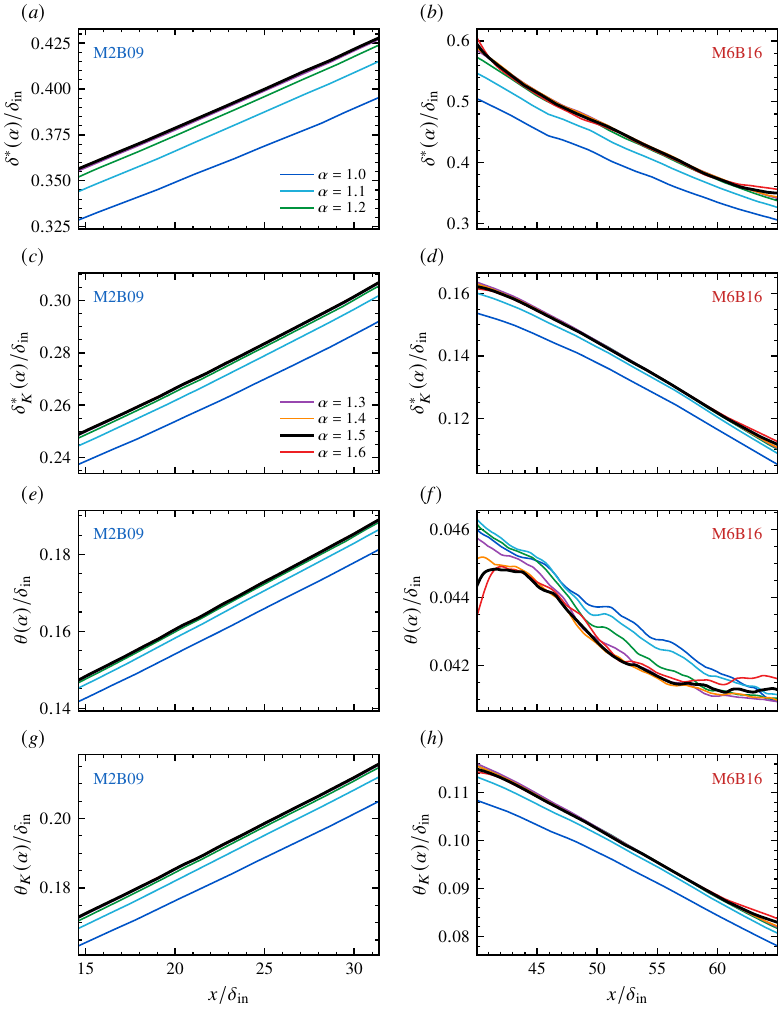}
    \captionsetup{justification=raggedright}
    \caption{Sensitivity of the integral thicknesses (\textit{a},\textit{b}) $\delta^*(\alpha)/\delta_{\mathrm{in}}$, (\textit{c},\textit{d}) $\delta_K^*(\alpha)/\delta_{\mathrm{in}}$, (\textit{e},\textit{f}) $\theta(\alpha)/\delta_{\mathrm{in}}$ and (\textit{g},\textit{h}) $\theta_K(\alpha)/\delta_{\mathrm{in}}$ to the upper integration limit $h_\alpha=\alpha\delta$ ($\alpha=1.0,1.1,\ldots,1.6$) over the retained analysis intervals of M2B09 (left column: \textit{a},\textit{c},\textit{e},\textit{g}) and M6B16 (right column: \textit{b},\textit{d},\textit{f},\textit{h}). The colour key in (\textit{a},\textit{c}) applies to all panels, with the thick black line denoting the adopted $\alpha=1.5$.}
    \label{Fig:integral_thickness}
\end{figure}

In the presence of inclined compression waves, the external velocity and density vary weakly with wall-normal distance, so altering the upper integration bound modifies both the reference state and the integration domain. For a given upper limit $h_\alpha=\alpha\delta$, the reference velocity and density are sampled locally at $y=h_\alpha$ (with $U=\bar u$),
\begin{equation}
    U_\alpha=U(x,h_\alpha),\qquad
    \rho_\alpha=\bar{\rho}(x,h_\alpha),
    \label{eq:integral_references}
\end{equation}
and the compressible and kinematic displacement and momentum thicknesses are defined by
\begin{equation}
\begin{aligned}
    \delta^*(\alpha)&=\int_0^{h_\alpha}
       \left[1-\frac{\bar{\rho}(y)U(y)}{\rho_\alpha U_\alpha}\right]\,\mathrm{d}y, &
    \delta_K^*(\alpha)&=\int_0^{h_\alpha}
       \left[1-\frac{U(y)}{U_\alpha}\right]\,\mathrm{d}y,\\
    \theta(\alpha)&=\int_0^{h_\alpha}
       \frac{\bar{\rho}(y)U(y)}{\rho_\alpha U_\alpha}
       \left[1-\frac{U(y)}{U_\alpha}\right]\,\mathrm{d}y, &
    \theta_K(\alpha)&=\int_0^{h_\alpha}
       \frac{U(y)}{U_\alpha}
       \left[1-\frac{U(y)}{U_\alpha}\right]\,\mathrm{d}y,
\end{aligned}
\label{eq:integral_thickness_definitions}
\end{equation}
while formal edge quantities ($U_e,\rho_e,T_e,\mathit{Ma}_e$) are sampled at $y=\delta$.

As shown in figure~\ref{Fig:integral_thickness}, once $\alpha$ reaches $1.4$, further increasing the upper limit across $\alpha=1.4\text{--}1.6$ produces negligible change in $\delta^*$, $\delta_K^*$, $\theta$ or $\theta_K$: relative to $\alpha=1.5$, the variation across all four thicknesses remains below $0.06\%$ in M2B09 and below $2.1\%$ in M6B16 throughout their respective analysis intervals. We accordingly adopt $\alpha=1.5$ throughout the present analysis.

\end{document}